\documentclass[journal]{IEEEtran}
\IEEEoverridecommandlockouts
\makeatletter
\def\ps@headings{%
\def\@oddhead{\mbox{}\scriptsize\rightmark \hfil \thepage}%
\def\@evenhead{\scriptsize\thepage \hfil \leftmark\mbox{}}%
\def\@oddfoot{}%
\def\@evenfoot{}}
\makeatother
\usepackage{subfigure}
\usepackage{colortbl}
\usepackage{bm}

\usepackage{graphicx}  % Written by David Carlisle and Sebastian Rahtz
\usepackage{url}       % Written by Donald Arseneau

\usepackage{amsmath}   % Based on the American Mathematical Society
\usepackage{cite}

\usepackage{amsfonts,amssymb}

\usepackage{stfloats}

\usepackage{cases}
\usepackage{algorithm}
\usepackage{multirow}
\usepackage{algorithmic}
\usepackage{stfloats}%%%% �Ҽӵ�
\usepackage{epstopdf}%LRY ��
\usepackage{esint}
\usepackage{xcolor}
\usepackage{xpatch}
\makeatletter
\def\changeBibColor#1{%
	\in@{#1}{FR3_ISAC,sensing_RIS7,Near-Field-ris,sensing_RIS3,sensing_RIS4,sensing_RIS2}
	\ifin@\color{blue}\else\normalcolor\fi
}
\xpatchcmd\@bibitem
{\item}
{\changeBibColor{#1}\item}
{}{\fail}
\xpatchcmd\@lbibitem
{\item}
{\changeBibColor{#2}\item}
{}{\fail}

\newcommand{\Rmnum}[1]{\expandafter\@slowromancap\romannumeral #1@}

\makeatother

\newcommand{\ls}[1]
    {\dimen0=\fontdimen6\the\font
     \lineskip=#1\dimen0
     \advance\lineskip.5\fontdimen5\the\font
     \advance\lineskip-\dimen0
     \lineskiplimit=.9\lineskip
     \baselineskip=\lineskip
     \advance\baselineskip\dimen0
     \normallineskip\lineskip
     \normallineskiplimit\lineskiplimit
     \normalbaselineskip\baselineskip
     \ignorespaces
    }

\begin{document}

\title{Mode-Diversity Enhanced Decentralized \\Near-Field Sensing and Communications \\with Multi-Functional RIS}
\vspace{10pt}

\author{
\IEEEauthorblockN{Xiao Zheng, \emph{Graduate Student Member}, \emph{IEEE}, Wenchi Cheng, \emph{Senior Member}, \emph{IEEE}, Jingqing Wang, \emph{Member}, \emph{IEEE}}

%\IEEEauthorblockA{$^{\dagger}$State Key Laboratory of Integrated Services Networks, Xidian University, Xi'an, China\\$^{\ddagger}$School of Engineering, University of Kent, Canterbury, United Kingdom\\
%E-mails: \{\emph{zheng\_xiao@stu.xidian.edu.cn, wccheng@xidian.edu.cn, j.z.wang@kent.ac.uk}\}}

%\vspace{-25pt}
\thanks{
Xiao Zheng, Wenchi Cheng, and Jingqing Wang are with Xidian University, Xi'an, 710071, China (e-mails: zheng\_xiao@stu.xidian.edu.cn; wccheng@xidian.edu.cn; jqwangxd@xidian.edu.cn).
}
}
%He is currently with CICT Mobile Communication Technology Co., Ltd., Wuhan, China (e-mail: zhengxiao@cictmobile.com).
\maketitle

\begin{abstract}
Reconfigurable intelligent surface (RIS) with large aperture has emerged as a key technology for sixth-generation (6G) to compensate for severe high-frequency path loss at a low cost and high energy efficiency. While the advance of multi-functional RIS brings additional degrees of freedoms (DoFs), it also imposes stringent challenges on channel estimation (CE) and beamforming control, especially considering the near-field spherical wave effect and hardware-constrained discrete phase shifts. Existing centralized control schemes suffer from prohibitive pilot overhead and high latency, while neglecting the quantization errors induced by discrete phase shifts leads to significant performance degradation. To address these issues, this paper proposes a novel multi-functional RIS-assisted decentralized sensing and communication scheme. Specifically, a decentralized channel reconstruction and mode-diversity enhanced location sensing scheme is proposed. {Therein, an angle-dependent near-field codebook and an orthogonal matching pursuit (OMP)-based channel reconstruction algorithm are proposed at the base-station (BS) side.} {Then, the mode-diversity enhanced sensing algorithm is developed at the RIS side by exploiting the RIS's mode-switching capability to capture mode-diversity gain, which provides an approximately 0.5-bit equivalent improvement in phase-shift quantization accuracy under the analytical conditions.} Furthermore, a decentralized beamforming design is developed to support real-time adaptability to UE mobility and endow the RIS with autonomous control capability. Simulation results verify the effectiveness of the proposed scheme in mitigating phase quantization errors and reducing control overhead.
\end{abstract}

\vspace{5pt}


    \vspace{-15pt}  
\section{Introduction}
\IEEEPARstart{T}{he} evolution towards sixth-generation (6G) and beyond (B6G) networks is precipitating a fundamental paradigm shift from solely data-centric transmission to the convergence of physical and digital worlds. Emerging hyper-connectivity scenarios mandate not only ultra-high data rates but also ubiquitous environmental awareness\cite{B6G}. {\color{blue}Recent studies have further highlighted the potential of Frequency Range 3 (FR3) for integrated sensing and communication (ISAC) in 6G, where the available bandwidth and large-scale multiple-input multiple-output (MIMO) arrays can support high-resolution sensing and high-rate communications\cite{FR3_ISAC}. These opportunities, however, are accompanied by practical challenges, including coexistence with incumbent services, accurate near-/far-field channel modeling for extremely large aperture arrays, and efficient real-time signal processing.} Moreover, realizing these capabilities solely through conventional active technologies, such as extremely large-scale MIMO, may incur prohibitive energy consumption and hardware costs, creating a sustainability bottleneck for future network densification. In this context, reconfigurable intelligent surface (RIS), comprising massive low-cost metamaterial elements, has been identified as a transformative solution to reconcile the conflict between performance growth and energy efficiency by programmably reshaping the electromagnetic propagation environment\cite{Yinong_TWC,Yinong_TVT}. Recently, following advances in metamaterials, diverse types of RIS, e.g., simultaneously transmitting and reflecting surfaces (STARS), absorptive surfaces, and flexible intelligent metasurfaces (FIMs), have emerged with tailored structures and functionalities to support diverse application requirements. Such flexible element-level hardware designs endow RISs with multi-functional processing capabilities, thereby providing additional degrees of freedom (DoFs) for system design\cite{STAR_RIS2,absorptive_RIS1,FIM1}.

However, unlocking the full potential of multi-functional RISs in practical deployments faces severe challenges, especially in the near-field region inherent to large-aperture surfaces in 6G\cite{RIS-size}. Firstly, the precise control of RIS heavily relies on the acquisition of channel state information (CSI). In the near-field region, which is typical for large-scale RIS in high frequency bands, the electromagnetic field exhibits a spherical wavefront rather than a planar one\cite{Near-Field-ris}. This non-linear phase distribution invalidates traditional far-field channel estimation (CE) methods, leading to enormous pilot overhead and computational complexity to capture the high-dimensional near-field channel parameters\cite{near_field_Challenge}. Second, realizing multi-functionality often incurs high signaling overhead. Existing architectures predominantly rely on centralized control, where channel estimation and beamforming are jointly processed at the base station (BS). {Such architectures lead to prohibitive signaling and feedback overhead and latency that hinder the real-time environmental control capability of RIS}\cite{Distributed_advantage,Distributed_advantage2}. %Also, the centralized control also necessitates remodeling modification in existing protocols for the control of RIS, which is not conducive to the compatibility with the existing system.

To address such problems, a new paradigm for RIS configuration by utilizing various schemes (e.g., sensors, vision, sensing) to capture the motion UE emerges, referring to self-adaptive RIS architecture, with the potential to aid the RIS operation with dramatically reduced overhead\cite{sensing_RIS1,sensing_RIS7,sensing_RIS4,sensing_RIS6,sensing_RIS2,sensing_RIS3,sensing_RIS5}. {
Existing sensing/self-adaptive RIS works can be generally divided into several categories. Power-detector or hologram-based RIS can retrieve the UE location from the measured microwave hologram and then configure the RIS beam pattern, which is effective for reducing BS-side control dependence\cite{sensing_RIS1,sensing_RIS7,sensing_RIS4,sensing_RIS6}. Sensor-integrated smart metasurfaces use additional sensors, such as gyroscopes, temperature sensors, humidity sensors, or light sensors, to support environment-aware reconfiguration\cite{sensing_RIS2}. Vision/CNN-assisted metasurfaces exploit cameras and learning models to detect moving targets and realize automatic beam tracking\cite{sensing_RIS3,sensing_RIS5}. These designs provide useful sensing capabilities for RIS self-adaptation. However, an important gap for practical near-field RIS systems still exists.
}

%For example, the authors in  proposed a novel self-controlled RIS integrated with a power detector that can record a hologram created from simultaneous microwave illumination from the BS and the user equipment (UE). Then, by processing the measured hologram, the RIS can directly retrieve the UE's location and therewith configure the beam pattern towards the UE. {The authors in \cite{sensing_RIS2} developed a smart metasurface that has self-adaptive reprogrammable functionalities by integrating additional sensors (e.g. gyroscope, humidity, temperature, illuminating light) on RIS.} Without human participation, it can adjust self-adaptively the EM radiation beams via different rotations of the metasurface. The authors in \cite{sensing_RIS3} proposed an automatic metasurface system to perform target tracking and wireless communications, where computer vision integrated with a convolutional neural network (CNN) can automatically detect the locations of moving targets to realize the smart beam tracking. 

{
Specifically, although existing self-adaptive RIS designs can reduce the dependence on BS-side control, they mainly focus on sensing-assisted configuration and do not consider the discrete phase-shift degradation\cite{discrete_NF_RIS}. In near-field propagation, the mismatch between the ideal continuous spherical phase and the available discrete states introduces non-uniform phase quantization errors, which greatly deteriorates the sensing performance as it blurs the phase difference from different paths that sensing depends on. Existing discrete-phase RIS studies usually regard phase quantization errors as unavoidable performance losses, while the mode-switching capability of multi-functional RIS has not been fully exploited to compensate for quantization-induced sensing degradation. In addition, most existing works necessitate complex hardware architecture or expensive device with high processor requirements, which fundamentally undermines the low-cost and low-power premise of RIS deployments.
}

Against this backdrop, we propose a decentralized sensing and communication framework based on a new multi-functional RIS architecture with joint reflection and absorption modes. {Compared with existing hologram-based RIS, the proposed scheme can improve the performance under practical discrete phase quantization with less hardware and synchronization overhead. Compared with sensor-integrated RIS, the proposed scheme can extract the true near-field spherical wavefront characteristics without complex parameters mapping.} The main contributions of this paper are summarized as follows:
\begin{itemize}
    \item We propose a novel multi-functional RIS architecture and a corresponding sensing and communication framework. This architecture endows the RIS with the capability to autonomously switch between reflection and absorption modes, enabling autonomous control operation without heavy reliance on the BS. Also, the trunk-based absorption mode selection scheme can greatly reduce the necessitated power indicator to decrease hardware complexity.
    \item We propose an angle-dependent near-field codebook and orthogonal matching pursuit (OMP)-based channel reconstruction scheme for the BS-RIS link by utilizing the sparsity of near-field channels and environmental similarity of channel. Furthermore, to improve the performance under inevitable quantization error, we develop a mode-diversity enhanced sensing algorithm to estimate UE's location, which exploits the mode-diversity of elements in different modes and fuses sensing results from both modes to achieve high-precision UE localization to mitigate the quantization error of phase shift. {\color{blue}Asymptotic analysis shows that the proposed mode-diversity mechanism provides an equivalent soft improvement of approximately 0.5 bit under the balanced two-mode analytical condition, while the improvement decreases as the mode allocation becomes increasingly imbalanced.}
    \item Based on the priori information acquired in the uplink sensing stage, we propose a decentralized beamforming design. The BS performs active beamforming to focus energy on the RIS, while the RIS autonomously aligns the reflected beam towards the UE based on local sensing data. This design can support real-time adaptation to UE's mobility and offers superior compatibility with existing network infrastructure. Simulations verify the superiority of our proposed scheme over traditional benchmarks, especially in lower quantization accuracy cases.
\end{itemize}

The remainder of this paper is organized as follows: Section II introduces the system model of the multi-functional RIS-assisted near-field communications, including the proposed element-wise RIS structure and the channel model. Section III develops the decentralized sensing and communication scheme, where the frame structure is firstly presented to enable RIS's autonomy. Then, the detailed uplink and downlink stages including channel reconstruction, location sensing, and decentralized beamforming are developed. Simulations are demonstrated in Section IV and finally Section V concludes the paper.

\emph{Notations:} Straight bold lowercase and uppercase represent vectors and matrices, respectively. $\left[\cdot\right]^{H}$ denote the conjugate-transpose operations; $\left\lVert\cdot \right\rVert $ denotes the Euclidean norm of the argument; $\left\lVert\cdot \right\rVert _{\rm F}$ denotes the Frobenius norm of the argument; Diag$(\cdot)$ denotes the diagonalization operation; $\text{mod}$ denotes the modulo operation; $\odot$ denotes the Hadamard product; $\angle$ denotes the phase of a complex number; ${[\mathbf{a}]_m}$ denotes the $m$-th item of the vector ${\mathbf{a}}$; $\boldsymbol{1}_{M}$ denotes the vector with $M$ ones.
     
\vspace{-10pt}  
\section{System Model}
\begin{figure}[t]
    \centerline{\includegraphics[width=8cm]{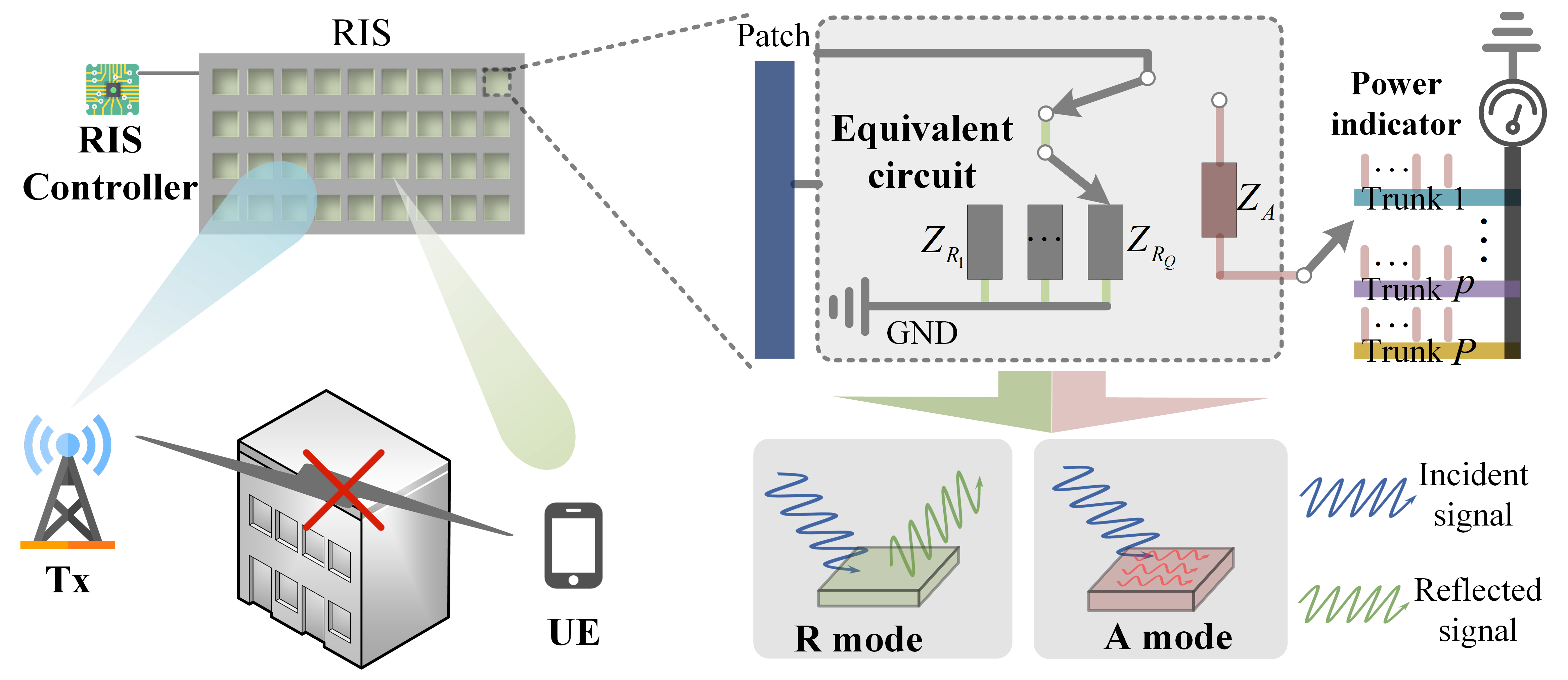}}
        \caption{The system model for multi-functional RIS-assisted near-field communications.}
        \label{fig1}
        \vspace{-15 pt}
\end{figure}
Fig.~\ref{fig1} depicts the system model of RIS-assisted , where the BS is equipped with $N$ antennas to communicate with a single antenna UE, and the line-of-sight (LoS) link is blocked due to the weak penetration of signal within high frequency bands. Without loss of generality, here the time division duplexing (TDD) protocol is adopted so that users are allocated with independent time resources and without interference. The RIS with $M$ elements equipped with a single antenna RIS controller is deployed between the BS and UE to construct the virtual LoS link. {Typically, the locations of BS and RIS are fixed, so that we assume that the location of the BS is perfectly known at the BS and RIS controller. However, the fixed deployment does not imply that the complete BS-RIS channel state information is perfectly available. In practice, the path gains and scatterer-dependent near-field channel parameters are still unknown and need to be acquired.} The location of the $n$-th antenna of the BS, the location of the $m$-th element of RIS, the location of the RIS controller, and the location of UE in the 3D Cartesian coordinate system are denoted by ${\boldsymbol{\rm  t}}_{n}=\left[t_{n,x},t_{n,y},t_{n,z}\right] $, $\boldsymbol{\rm  r}_{m}=\left[r_{m,x},r_{m,y},r_{m,z}\right] $, $\boldsymbol{\rm r}_c=\left[r_{c,x},r_{c,y},r_{c,z}\right] $ and $\boldsymbol{\rm u}=\left[u_{x},u_{y},u_{z}\right] $, respectively, with $n=1,\cdots, N$ and $m=1,\cdots, M$, respectively. Generally, the mobility of UE and the inevitable environment noise will lead to an erroneous estimation result of UE's location. Hence, the estimation result of UE, is denoted by $\hat{\boldsymbol{\rm u}}=\left[\hat{u}_{x},\hat{u}_{y},\hat{u}_{z}\right]$.

    \vspace{-10pt}  
\subsection{Multi-Functional RIS Model}
The equivalent circuits of the proposed multi-function RIS model are depicted in the right part of Fig.~\ref{fig1}, where each RIS comprises massive elements with configurable absorption or reflection modes. Generally, the mode configuration can be easily achieved by a simple single pole double throw (SPDT) to select the branch circuit with different equivalent impedances. In the absorption mode, RIS elements can absorb the energy of incident signals, e.g., achieving the impedance matching. Then, the absorbed signals are fed into different trunks, followed by $P_A$ public phase shifters to align these signals. For example, when $P_A=4$, the elements in absorption mode actually give a 2-bit phase shift solution for the absorbed signals. Finally, the collected signals in different trunks gather, whose power is measured by the power indicator. {
The public trunks in the absorption branch can be implemented by microstrip lines, coplanar waveguides, or other RF feeding networks. Each absorbed signal is coupled to one trunk, which is followed by a public phase shifter and a power measurement circuit, thereby avoiding element-wise RF chains. The physical feeding line introduces a deterministic propagation phase. Since the RIS layout is fixed, this phase can be obtained by electromagnetic simulation or calibration and included in the effective absorption phase. Under the narrowband pilot assumption, this fixed phase offset can be compensated in the phase-selection process, while wideband implementations may require equal-length routing or true-time-delay compensation.}\footnote{{
The proposed multi-functional RIS is related to hybrid RIS, semi-passive RIS, and sensor-enhanced RIS, but differs in its operating mechanism. Instead of relying on element-wise RF chains or external sensors, each element is switched between reflection and absorption modes, where the absorbed signals are combined through public trunks and measured by power indicators. More importantly, the mode switching is designed according to the phase quantization error and channel contribution, so that two mode-dependent sensing results can be fused to mitigate near-field quantization-induced sensing degradation. Hence, the main advantage of the proposed architecture is the exploitation of reflection/absorption mode diversity for decentralized sensing and autonomous RIS configuration with moderate hardware overhead.
}}. Additionally, the reflection mode is the typical RIS with the function of programmable phase control. In the reflection mode, the phase shifts of RIS elements can be configured by tuning the impedances.

{ The proposed SPDT mode-switching architecture can be physically realized using PIN diodes. In the reflection mode, the signal routes to varactor diodes for phase shifting. In the absorption mode, it routes to an impedance-matched network integrated with an envelope detector, which outputs a DC voltage proportional to the incident RF power. This avoids deploying complex RF chains at the RIS. The decentralized architecture significantly reduces the system latency by eliminating the need for massive CSI feedback to the BS, restricting the delay purely to the local processing time. Furthermore, relying only on passive components and a low-power envelope detector, the energy footprint remains strictly bounded, preserving the energy-efficient nature of the RIS.}

Correspondingly, the coefficient matrix of RIS is denoted by $\boldsymbol{\Theta}={\rm Diag}(\left[\rho_{1},\cdots,\rho _{M}\right] )\in \mathbb{C}^{M\times M}$. Therein, the equivalent coefficients of the RIS elements of the $m$-th elements, denoted by $\rho_m$, can be expressed as follows:
\begin{align}
    \rho_m=\frac{Z_{ in}-\eta_0}{Z_{ in}+\eta_0}= {\alpha_m}  e^{\jmath\phi_m}, \label{coefficients}
\end{align}
where the amplitude and the phase of the reflection coefficient $\rho_m$ can be derived by 
\vspace{-5pt}
\begin{equation}
    \begin{cases}
       \alpha_m= \left\lvert \rho_m\right\rvert ;\\
        \phi_m=\text{arctan}\left(\frac{\text{Im}\left(\rho_m\right) }{\text{Re}\left(\rho_m\right) }\right),
    \end{cases}
\end{equation}
and $Z_{ in}$ is the equivalent input impedance of RIS element, satisfying 
\begin{equation}
Z_{ in}\in \mathcal{R}\cup \mathcal{A} {=}\left\{\left\{Z_{R,1},\cdots,Z_{R,P_R}\right\} ,\left\{Z_A\right\} \right\}.
\end{equation}
Therein, $\mathcal{R}\overset{\triangle }{=}\left\{Z_{R,1},\cdots,Z_{R,P_R}\right\}$  and $\mathcal{A}\overset{\triangle }{=}Z_A$ is the set of impedances for the reflection and absorption modes, respectively. Also, $\alpha_m$ and $\phi_m$ is the amplitude and phase components of the coefficient for the $m$-th element, respectively. In this work, the design of the amplitude of coefficients with respect to RIS elements is not considered, so we let all of the coefficients with the same mode share the same power scaling factor with $\alpha_r$ and $\alpha_a$ being the amplitudes of reflected and absorbed coefficients, respectively. It is noteworthy that the function of the absorption mode is to sensing the location of UE while providing an additional gain of diversity corresponding to location estimation. Here we first define the parameters and the detailed design principle will be introduced in the following. In specific, we denote by $M_r$ and $M_a$ the number of elements in reflection and absorption modes, respectively. Hence, the reflected coefficients matrix, denoted by $\boldsymbol{\Theta_r}$, can be defined as $\boldsymbol{\Theta_r}={\rm Diag}(\boldsymbol{{ \vartheta _r}})={\rm Diag}(\left[\rho_{1},\cdots,\rho _{M_r}\right] )\in \mathbb{C}^{M_r\times M_r}$, where $\boldsymbol{ \vartheta _r}=\left[\rho_{1},\cdots,\rho _{M_r}\right]\in \mathbb{C}^{1\times M_r}$ is the phase shift vector of the elements in the reflection mode. Therein, the coefficient of the $m$-th RIS element in reflection mode, denoted by $\rho_{R,m}$, can be expressed as follows:
\begin{equation}
    \rho_{R,m}=\alpha_r e^{\jmath \phi_{R,m}},     
\end{equation}
where $\alpha_r$ is the amplitude of the reflected gain generally less than 1. $\phi_{R,m}$ is the phase shift of the $m_r$-th reflected coefficient with discrete value, satisfying
\begin{equation}
    \phi_{R,m}\in \mathcal{P}_R \triangleq \left\{0, \frac{2\pi}{P_R},\cdots,\frac{2\pi\left(P_R-1\right)}{P_R}\right\},
\end{equation}
where $\mathcal{P}_R$ is the set of reflected phase shifts. Similarly, the absorbed coefficients matrix can be defined as $\boldsymbol{\Theta_a}={\rm Diag}(\boldsymbol{{ \vartheta _a}})={\rm Diag}(\left[\rho_{1},\cdots,\rho _{M_a}\right] )\in \mathbb{C}^{M_a\times M_a}$. Due to the designed public trunk, the absorbed coefficient can be also endowed with the equivalent function of phase shift, with the resolution of $P$ selectable phases. Hence, the coefficient of the $m$-th RIS element in absorption mode, denoted by $\rho_{A,m}$, can be expressed as follows:\vspace{-5pt}
\begin{equation}
    \rho_{A,m}=\alpha_a e^{\jmath \phi_{A,m}}, 
\end{equation}
where $\alpha_a$ is the amplitude of the absorptive gain generally less than 1. $P_A$ is number of phase shifts for the elements in absorption mode, satisfying
\begin{equation}
    \phi_{A,m}\in \mathcal{P}_A \triangleq\left\{0, \frac{2\pi}{P_A},\cdots,\frac{2\pi\left(P_A-1\right)}{P_A}\right\},
\end{equation}
where $\mathcal{P}_A$ is the set of available phase shifts for the elements in absorption mode. To relate the partial coefficients $\boldsymbol{\Theta_r}$ and $\boldsymbol{\Theta_a}$ with the overall coefficient matrix $\boldsymbol{\Theta}$, we define the selection vector, denoted by $\boldsymbol{\omega}=\left[\omega_1,\cdots,\omega_M\right]\in \mathbb{C}^{1\times M}$, that characterizing the function of SPDT to determine the modes of RIS elements, where the expression of the $m$-th element can be expressed as follows:
\begin{equation}
    \omega_m=
    \begin{cases}
        1, \quad \text{reflection mode};\\
        0, \quad \text{absorption mode}.
    \end{cases}
\end{equation}
$\boldsymbol{\omega}$ represents the set of the index for the effective element in reflection mode. Similarly, we define $\bar{\boldsymbol{\omega}}_m$ as the set of the index for the effective element in absorption mode, which holds the contrary value with respect to $\boldsymbol{\omega}$ for 0/1 under the same index. We denote by $\mathcal{I}$ and $\mathcal{J}$ the set comprising the index of element in reflection and absorption modes, respectively, whose expressions can be written by 
\begin{equation}
        \mathcal{I}=\left\{{m\mid \omega_m=1, 1\leq m \leq M}\right\} 
\end{equation}      
and
\begin{equation}  
        \mathcal{J}=\left\{{m\mid \omega_m=0, 1\leq m \leq M}\right\} ,
\end{equation}
respectively, satisfying $\mathcal{I}\cup \mathcal{J}=\left\{1, \dots, M\right\} $ while $\mathcal{I} \cap \mathcal{J} = \emptyset$. The unique case to form $\boldsymbol{\omega}$ by the basis vectors can be expressed as $\boldsymbol{\omega}=\sum_{m \in \mathcal{I}}\boldsymbol{e}_m$. Let $I=\left\{i_1,i_2,\cdots,i_{M_r}\right\}$ where $i_1<i_2<\cdots<i_{M_r}$. Then, the selection matrix for the reflection mode, denoted by $\mathbf{S}_r\in \mathbb{C}^{M\times M_a}$, can be constructed as follows:
\begin{equation}
\mathbf{S}_r =\left[\boldsymbol{e}_{i_1},\boldsymbol{e}_{i_2},\cdots,\boldsymbol{e}_{i_{M_r}}\right].
\end{equation}
Then, the reflected coefficients $\boldsymbol{\Theta_r}$ can be derived by 
\begin{equation}
    \boldsymbol{\Theta_r}=\mathbf{S}_r^T \boldsymbol{\Theta} \mathbf{S}_r.
\end{equation}
Similarly, the absorptive coefficients can be formulated as the same way, which can be expressed by $ \boldsymbol{\Theta_a}=\mathbf{S}_a^T \boldsymbol{\Theta} \mathbf{S}_a$, where $\mathbf{S}_a$ is the selection matrix for the absorption mode. For simplicity, we omit the detailed derivation here. 

\subsection{Channel Model}
As the near-field transmission generally occurs in the RIS-assisted communications, in this paper we consider the near-field transmission channel model. In details, in the considered scenario, we denote by $\boldsymbol{\rm H}_{br}\in \mathbb{C}^{M\times N}$, $\boldsymbol{\rm h}_{ru}\in \mathbb{C}^{M\times 1}$, $\boldsymbol{\rm h}_{bc}\in \mathbb{C}^{N\times 1}$, $\boldsymbol{\rm h}_{rc}\in \mathbb{C}^{M\times 1}$, and ${h}_{cu}$ the channel between the two arbitrary nodes determined by the subscripts including $\left\{{b, r, c, u}\right\} $, which denote the BS, RIS, RIS's controller, and UE, respectively. In specific, according to the near-field channel, $\mathbf{H}_{br}$ can be expressed as follows:
\begin{equation}
\mathbf{H}_{br}=\frac{1}{\sqrt{L}} \sum_{l=1}^{L} g_{br,l} \mathbf{b}_{r}\left( \theta_{r,l}, \phi_{r,l}, d_{r,l}\right) \mathbf{b}_{b}^{{H}}\left( \theta_{b,l}, \phi_{b,l},d_{b,l}\right),    
\end{equation}
{where $L$ denotes the number of scatterers between the channel from BS to RIS, $g_{br,l}$ is the channel gain of the $l$-th path between BS and RIS with $l=1,2,\cdots,L$, $\mathbf{b}_{r}(\cdot)\in \mathbb{C}^{M\times 1}$ and $\mathbf{b}_{b}(\cdot)\in \mathbb{C}^{N\times 1}$ denote the near-field steering vectors of RIS and BS, respectively}, and the parameters inside $\left\{\theta_{\mu ,l}, \phi_{\mu,l}, d_{\mu,l}\right\} $ with $\mu \in \left\{b,r\right\} $ representing the elevation, azimuth and distance in the $l$-th path for the RIS and BS, respectively. In addition, as the RIS controller is deployed on the RIS, the signal from BS to RIS and RIS controller experiences highly correlated channel conditions, i,e., the similar distribution of scatterers. Hence, $\boldsymbol{\rm h}_{bc}$ can be expressed as follows:\vspace{-5pt}
\begin{equation}
    \begin{aligned}
    \boldsymbol{\rm h}_{bc}&\approx\frac{1}{\sqrt{L}} \sum_{l=1}^{L} g_{bc,l} \mathbf{b}_{b}\left( \theta_{b,l}, \phi_{b,l},d_{b,l}\right),            
    \end{aligned}
\end{equation}
where $g_{bc,l}$ denotes the channel gain of the $l$-th path between the RIS controller and BS. As the RIS is generally deployed near the UE side, the transmissions between RIS, UE, and RIS controller are typically LoS dominated. Hence, $\boldsymbol{\rm h}_{ru}$ can be expressed as follows:
\begin{equation}
    \boldsymbol{\rm h}_{ru}=\left[g_{ru,1}e^{-2\jmath \pi d_{ru,1}/\lambda},\cdots,g_{ru,M}e^{-2\jmath \pi d_{ru,M}/\lambda}\right]^T,
\end{equation}
where $d_{ru,m}$ is the distance between the $m$-th RIS element and controller expressed by $d_{ru,m}= \left\lVert \mathbf{r}_m -\mathbf{u} \right\rVert $, $g_{ru,m}=\lambda/\left(4 \pi d_{ru,m} \right)$ is the pathloss of the $m$-th element of $\boldsymbol{\rm h}_{ru}$ according to the Friis transmission equation. In the following, we also leverage the signal processing capability of RIS to assist the sensing stage for the RIS controller. Similarly, $\boldsymbol{\rm h}_{rc}$ can be similarly expressed as follows:
\begin{equation}
    \boldsymbol{\rm h}_{rc}=\left[g_{rc,1}e^{-2\jmath \pi d_{rc,1}/\lambda},\cdots,g_{rc,M}e^{-2\jmath \pi d_{rc,M}/\lambda}\right]^T,
\end{equation}
where $d_{rc,m}$ is the distance between the $m$-th RIS element and UE expressed by $d_{rc,m}=\left\lVert \mathbf{r}_m -\mathbf{c} \right\rVert $, and $g_{rc,m}=\lambda/\left(4 \pi d_{rc,m} \right)$ is the pathloss of the $m$-th element of $\boldsymbol{\rm h}_{rc}$. Also, ${h}_{cu}=g_{cu}e^{-2\jmath \pi d_{cu}/\lambda}$ where $d_{cu}$ is the distance from the RIS's controller to UE with $d_{cu}=\left\lVert \mathbf{c} -\mathbf{u} \right\rVert $ and $g_{ru}=\lambda/\left(4 \pi d_{cu} \right)$. Without loss of generality, all of the channels are reciprocal in the considered TDD protocol, i.e., the channel holds the same parameter for both uplink and downlink transmission. 

Hence, in the uplink, the received signal at the RIS controller, denoted by $y_c$, can be expressed as follows:
\begin{equation}
    y_c=\boldsymbol{\rm h}_{rc}^T \boldsymbol{\Theta} \text{Diag}(\boldsymbol{\omega}) \boldsymbol{\rm h}_{ru} x_u+n_{R,u}, \label{yc}
\end{equation}
where $x_u$ denotes the uplink training symbol with $\left\lvert x_u \right\rvert ^2=1$, $n_{R,u}$ is the Additive White Gaussian Noise (AWGN) noise for the reflected circuits following $n_{R,u} \thicksim \mathcal{C} \mathcal{N}\left(0,\sigma_{R,u}^2\right) $. Also, in the proposed design, part of the signal is directly absorbed by the element in the absorption mode. Therein, the absorbed signal, denoted by $y_a$, can be expressed as follows:
\begin{equation}
    y_a= \boldsymbol{1}_{M}^T \boldsymbol{\Theta} \text{Diag}(\bar{\boldsymbol{\omega}}) \boldsymbol{\rm h}_{ru} x_u+n_{A,u},
\end{equation}
where $n_{A,u}$ is the AWGN noise for the absorbed circuits following $n_{A,u} \thicksim \mathcal{C} \mathcal{N}\left(0,\sigma_{A,u}^2\right) $ and $\bar{\boldsymbol{\omega}}=\boldsymbol{1}_{M}-\boldsymbol{\omega}$. Then, in the downlink, assuming that the transmit signal sent by the BS is $x_d$, the signal received by the UE, denoted by $y_u$, can be expressed as follows:
\begin{equation}
    y_u= \boldsymbol{\rm h}_{ru}^T \boldsymbol{\Theta} \boldsymbol{\rm H}_{br} \boldsymbol{\rm w} x_d+n_d,
\end{equation}
where $\boldsymbol{\rm w}\in \mathbb{C}^{N\times 1}$ is the precoding vector at the BS satisfying $\boldsymbol{\rm w}^{\rm H}\boldsymbol{\rm w}= 1$, and $n_u$ is the AWGN noise following $n_d \thicksim \mathcal{C} \mathcal{N}\left(0,\sigma_d^2\right)$. It is noteworthy that in the downlink, all RIS elements are in reflection mode, rendering $\boldsymbol{\omega}=\boldsymbol{1}_M$.

\section{Decentralized Sensing and Communication design}
\begin{figure}[t]
    \centerline{\includegraphics[width=8cm]{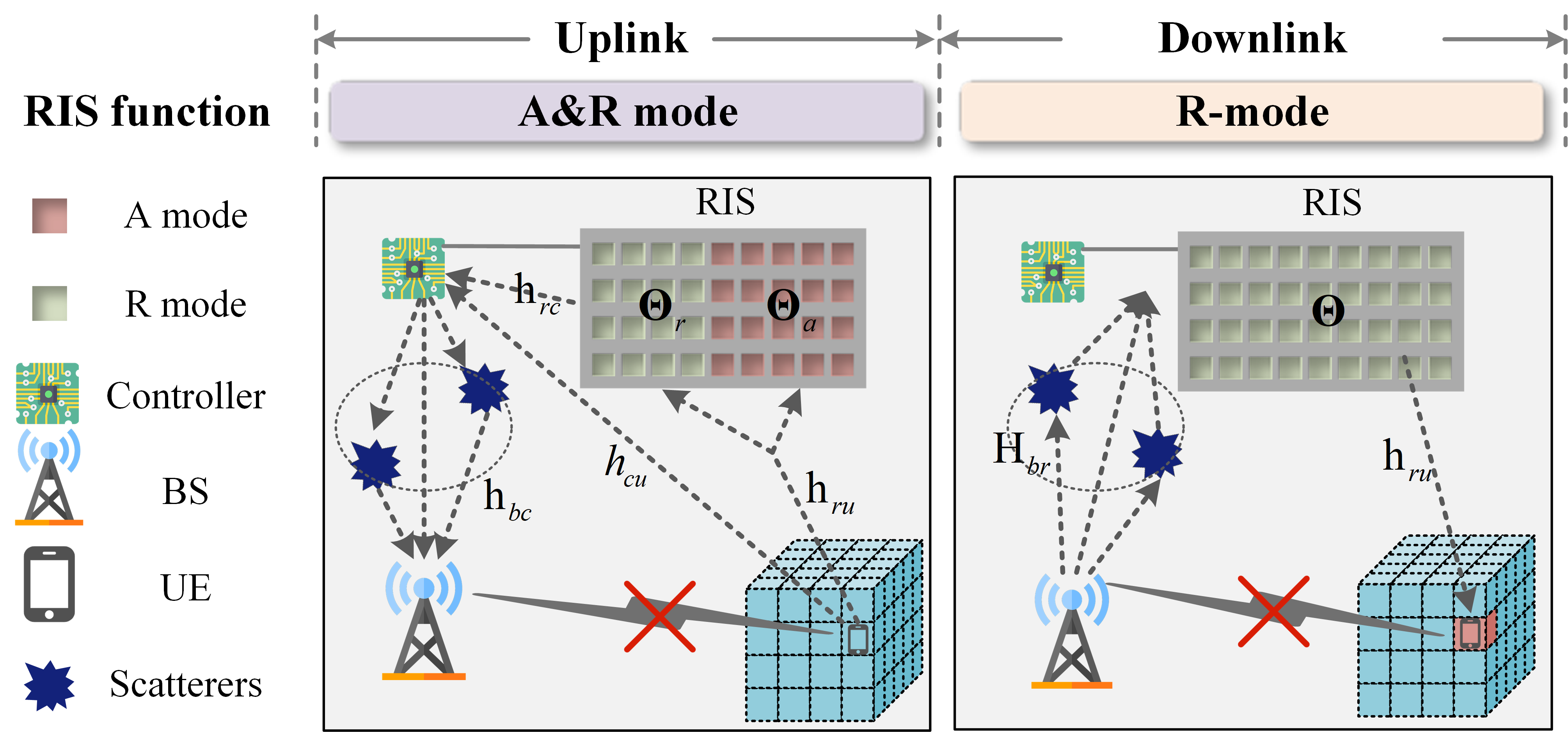}}
        \caption{The proposed multi-functional RIS-assisted decentralized sensing and communication.}
        \label{frame}
                \vspace{-13 pt}
\end{figure}
In this section, we propose the detailed decentralized sensing and communication based on the multi-functional RIS comprising both uplink and downlink stages. The main target in the uplink stage is to capture the parameters of RIS-associated channel, which are used as prior information for the BS's beamforming and the autonomous configuration of RIS for the downlink transmission.
    \vspace{-10pt}  
\subsection{The Proposed Sensing and Communication Structure}
Fig.~\ref{frame} depicts the proposed multi-functional RIS-assisted sensing and communication structure, where the A mode and R mode denote the RIS element in absorption mode and reflection mode, respectively. With the considered TDD protocol, each transmission comprises the uplink and downlink stage under different sub-slot. Specifically, the main target in the uplink stage is to capture the parameters of RIS-associated channel. To determine the active beamforming at the BS and passive beamforming at the RIS, the channel parameters $\boldsymbol{\rm H}_{br}$ and $\mathbf{\rm h}_{ru}$ need to be known previously. Hence, to derive such two channel parameters in the uplink stage, two independent operations need to be satisfied. 

Firstly, the UE send the pilot symbol to the RIS, which is leveraged to sensing the UE's location. Under such circumstance, both absorption and reflection modes exist, where the part of signals is absorbed by the elements in absorption mode and then fed into different trunks in Fig.~\ref{fig1} while the other signals are reflected by the element in reflection mode and then received by the RIS's controller. By properly manipulating the RIS coefficients, the UE's location can be extracted by the impinging wave in the near-field region. Such element-splitting design can well resist the performance degradation under the discrete phase shift. More importantly, it offers a specific sensing diversity gain by the fusion of sensing results under different RIS modes. The estimated location of UE is then exploited to reconstruct the LoS dominated channel $\mathbf{\rm h}_{ru}$. Secondly, the RIS controller sends the pilot symbol to the BS to characterize the channel conditions at the BS side. Therein, as previously mentioned, the RIS controller is deployed on the RIS so that the signals from BS to RIS and RIS controller is highly correlative facing the similar channel condition, i,e., the same distribution of scatterers. Hence, the derived estimation result of the channel $\mathbf{\rm h}_{bc}$ is promising to acquire the surroundings to reconstruct the essential channel $\mathbf{\rm H}_{br}$. 

Then, in the downlink, based on the reconstructed channel parameters $\mathbf{\rm h}_{ru}$ and $\mathbf{\rm H}_{br}$, the near-field beamforming pattern and RIS's configuration can be determined. To release the high signaling overhead and computational complexity, in this paper we propose a decoupled beamforming scheme. In specific, we commence by designing the near-field codebook based on the inherent property of the near-field transmission with spherical wavefront. Then, the beamforming pattern at BS is determined by a linear combination method based on the probed channel conditions with respect to the scatterers. Additionally, the RIS configuration is designed on the basis of the sensed UE's location under the condition of pure LoS transmission.

\vspace{-10pt}
\subsection{Uplink Design}
As shown in Fig.~\ref{frame}, in the uplink stage, the main target is to reconstruct the two RIS-associated channels as a priori known information for BS's beamforming and RIS's configuration design. Therein, the reconstruction of the channel from BS to RIS leverages the environmental similarity of the bidirectional channel, while the reconstruction of the channel from UE to RIS exploits UE's location to recover the LoS dominated property. In the following, we detail the channel reconstruction scheme and UE's location sensing scheme.

\subsubsection{Channel Reconstruction at BS Side}
To enable the beamforming at the BS side, the channel parameter between the BS and RIS is essential. To overcome the enormous estimation overhead induced by the large number of RIS elements, we develop a parametric channel reconstruction scheme by leveraging the positional symbiosis of the proposed RIS structure. In specific, in the uplink phase of TDD, the RIS controller sends the pilot symbol $s$ to the base station with $\left\lvert s\right\rvert^2=1 $. The received signal $ \mathbf {y}_u \in \mathbb {C}^{N \times 1} $ at BS can be expressed as:\vspace{-5pt}
\begin{equation}
\mathbf{y}_u=\mathbf{h}_{bc} s+\mathbf{n}=\frac{1}{\sqrt{L}} \sum_{l=1}^{L} g_{bc,l} \mathbf{b}_{b}\left( \theta_{b,l}, \phi_{b,l},d_{b,l}\right) s+\mathbf{n},  \label{BS-estimation}
\end{equation}
where $\mathbf{n}\in \mathbb {C}^{N \times 1} $ is the AWGN noise following $\mathbf{n} \thicksim \mathcal{C} \mathcal{N}\left(\boldsymbol{0}_{N},\sigma_u^2 \boldsymbol{\rm I}_{N}\right)$. As the signal propagation in 6G frequency bands is generally sparse with small $L$, orthogonal matching pursuit (OMP) algorithm can solve the above estimation problem with low complexity. In Eq.~\eqref{BS-estimation}, the parameters need to be estimated can be represented by a set comprised of channel gains and positions of scatterers. To recover these parameters, we construct the overcomplete dictionary $\boldsymbol{\Psi} \in \mathbb{C} ^{N \times Q}$ that covers three-dimensional (3D) space with angle and distance, where $Q$ denotes the total number of the grid point in the dictionary. Therein, the azimuth and elevation angles, as well as distance, satisfying $\phi \in \left[-\pi, \pi\right] $, $\theta \in \left[0, \pi\right] $, and $d \in \left[d_{min}, d_{max}\right] $, are quantified as $Q_{\phi}$, $Q_{\theta}$, and $Q_{d}$ grid points, respectively, where $d_{min}$ and $d_{max}$ represent the minimum and maximum value of the distance from the scatterers to RIS controller, respectively. Generally, the quantization of angles $\phi$ and $\theta$ can be directly determined by uniform spacing. However, for the distance quantization, the non-linear coupling between angle and distance resolution in the near-field region must be considered. Otherwise, the near-field codebook will be extremely large that costs immense searching overhead, i.e., when $Q_{d}$ is a fixed value. To address such issue, we design the angle-dependent near-field codebook where the effective aperture related to the angle is used to design the quantization point of the distance for the focus limit in different directions. Therein, the quantization point of the distance is related to the angles, denoted by $Q_{d}\left(\phi,\theta\right) $.

Consider a rectangular array of size $L_x \times L_y$ located in the $xy$-plane ($z=0$). For a point located at a spatial angle $\triangleq (\theta, \phi)$, the physical array aperture is projected onto the plane perpendicular to the LoS path. The effective projected aperture (EPA) dimensions in the $x$-axis and $y$-axis, denoted by $D_{x}^{\text{eff}}$ and $D_{y}^{\text{eff}}$, respectively, are reduced by the direction cosines as follows:\vspace{-5pt}
\begin{equation}
D_{x}^{\text{eff}}= L_x \cos(\theta), \quad D_{y}^{\text{eff}} = L_y \cos(\phi).  
\end{equation}
Then, the effective array's size, denoted by $D^{\text{eff}}$, can be expressed as follows:
\begin{equation}
    D^{\text{eff}}=\sqrt{{D_{x}^{\text{eff}}}^2+{D_{y}^{\text{eff}}}^2}.
\end{equation}
Hence, the near-field region boundary is not isotropic but varies with the direction of propagation. We define the directional Rayleigh distance, denoted by $d_{\text{Ray}}(\theta, \phi)$, as the limit where the maximum phase error across the projected aperture equals $\pi/8$, which can be expressed as follows:
\begin{equation}
 \begin{aligned}
d_{\text{Ray}}(\theta, \phi) = \frac{2}{\lambda} \left[\left({D_{x}^{\text{eff}}}\right) ^2+\left({D_{y}^{\text{eff}}}\right) ^2\right] .  
 \end{aligned}
\end{equation}
This reveals that the near-field range will shrink with the increase of angle, which leads to the decrease of its focusing ability. Therefore, the near-field codebook with wide interval can be designed for larger angle to reduce the near-field codebook size. Traditional codebooks maintain a constant number of radial quantization levels regardless of the angle, leading to severe redundancy. To address this, we propose an angle-dependent codebook. The number of radial grids $Q_{d}(\theta, \phi)$ for a specific angular beam is dynamically scaled according to the focusing capability of the EPA as follows:\vspace{-5pt}
\begin{equation}
    Q_{d}(\theta, \phi) = \left\lceil N_{d}^{\max} \cdot \xi(\theta, \phi) \right\rceil,
\end{equation}
where $N_{d}^{\max}$ is the quantization level required at the boresight, and $\xi(\theta, \phi)$ is the scaling factor derived from the degradation of range resolution as follows:
\begin{equation}
\xi(\theta, \phi) = \frac{L_x^2 \cos^2\theta + L_y^2 \cos^2\phi}{L_x^2 + L_y^2}.
\end{equation}
Hence, the final near-field dictionary $\mathbf{\Psi}$ is constructed as the union of sub-codebooks for each quantized angle pair $(\theta_i, \phi_j)$ as follows:
\begin{equation}
\mathbf{\Psi} = \bigcup_{i=1}^{Q_\theta} \bigcup_{j=1}^{Q_\phi} \left\{ \mathbf{a}(\theta_i, \phi_j, d_{q_d}) \mid d_{q_d} = \frac{d_{\text{Ray}}(\theta_i, \phi_j)}{1 + q_d \cdot \eta_{\text{res}}}\right\}, \label{dictionary}
\end{equation}
where $q_d \in [1, Q_{d}(\theta_i, \phi_j)]$ and $\eta_{\text{res}}$ is the curvature resolution factor determined by the maximum allowable phase error across the aperture, such as $\pi/8$ in Rayleigh distance, leading to $\eta_{\text{res}} \propto \lambda/\left({D^{\text{eff}}}^2\right) $. {To verify the effectiveness of dictionary, we conduct the mutual coherence analysis. Specifically, the mutual coherence of the dictionary $\boldsymbol{\Psi}$, denoted by $\mu(\boldsymbol{\Psi})$, is defined as
\begin{equation}
\mu(\boldsymbol{\Psi}) = \max_{i \neq j} \frac{\left| \mathbf{a}_i^H \mathbf{a}_j \right|}{\|\mathbf{a}_i\|_2 \|\mathbf{a}_j\|_2}, \label{mutual_coherence}    
\end{equation}
where $\|\mathbf{a}_i\|_2 = \sqrt{N}$ for an $N$-element array. A smaller $\mu(\boldsymbol{\Psi})$ indicates lower worst-case atom collinearity and can improve the reliability of OMP support recovery when standard coherence-based sparse recovery conditions are satisfied. Conversely, $\mu(\boldsymbol{\Psi}) \to 1$ implies high collinearity and a higher risk of support mismatch. For two adjacent atoms at distances $d_1$ and $d_2$ under the same angle $(\theta, \phi)$, the second-order residual distance $\Delta r$ of the spherical wavefront at the array edge (maximum effective coordinate $x_{\max} = D^{\text{eff}}(\theta, \phi)/2$) relative to a planar wave is as follows:
\begin{equation}
\Delta r \approx \frac{x_{\max}^2}{2d} = \frac{\left(D^{\text{eff}}(\theta, \phi)\right)^2}{8d}.    
\end{equation}
Multiplying by the wavenumber $k = 2\pi/\lambda$ yields the residual phase function $\Phi(d)$:
\begin{equation}
\Phi(d) \approx \frac{\pi \left(D^{\text{eff}}(\theta, \phi)\right)^2}{4\lambda d}.    
\end{equation}
Let $\Delta(1/d) = \left| 1/d_1 - 1/d_2 \right|$ be the inverse distance step. The differential phase variation at the array edge is as follows: 
\begin{equation}
   \frac{\partial \Phi(d)}{\partial (1/d)} = \frac{\pi \left(D^{\text{eff}}(\theta, \phi)\right)^2}{4\lambda} \propto \left(D^{\text{eff}}(\theta, \phi)\right)^2. \label{phase_gradient} 
\end{equation}
This confirms that near-field focusing is proportional to $\left(D^{\text{eff}}(\theta, \phi)\right)^2$. In conventional uniform codebooks, $\Delta(1/d)$ is constant, yielding $\Delta \Phi \propto \left(D^{\text{eff}}(\theta, \phi)\right)^2$. At extreme tilt angles ($\theta \to \pi/2$), $D^{\text{eff}} \to 0$ and $\Delta \Phi \to 0$. Thus, sampled steering vectors become nearly identical ($\mathbf{a}_i \approx \mathbf{a}_j$), driving $\mu(\boldsymbol{\Psi}) \to 1$ and causing OMP failure.To eliminate this coherence singularity, the proposed angle-dependent codebook utilizes a dynamic scaling factor $\xi(\theta, \phi) \propto \left(D^{\text{eff}}(\theta, \phi)\right)^2$. Since the radial grid number $Q_{d}(\theta, \phi)$ is proportional to $\xi(\theta, \phi)$, the sampling step becomes spatially adaptive as follows:
\begin{equation}
 \Delta\left(\frac{1}{d_q}\right) \propto \frac{1}{Q_{d}(\theta, \phi)} \propto \frac{1}{\left(D^{\text{eff}}(\theta, \phi)\right)^2}. \label{adaptive_step}     
\end{equation}
Substituting this yields a constant maximum phase difference $\Delta \Phi_{\max}$ at the array edge as follows:
\begin{equation}
 \Delta \Phi_{\max} \approx \frac{\pi \left(D^{\text{eff}}(\theta, \phi)/2\right)^2}{\lambda} \Delta\left(\frac{1}{d_q}\right) = \text{Constant}. \label{constant_phase}     
\end{equation}
By applying this adaptive step, the proposed scheme achieves constant phase-difference sampling. The adaptive sampling helps avoid the coherence singularity and reduces redundant highly correlated atoms, thereby improving the robustness of the OMP channel reconstruction.}

Then, we denote by $\mathbf{r}_0$, $\Omega_0$, $\mathbf{A}_0$, and $\tau$ the residual, support set, atomic matrix, and iteration number and initialize them with $\mathbf{r}_0=\mathbf{y}_u$, $\Omega_0=\emptyset$, $\mathbf{A}_0=\left\{\right\} $, and $\tau=1$. By using 3D correlation match, in each iteration, the most relevant index can be derived by maximizing the inner product of residual and all atoms in the dictionary as follows:
\begin{equation}
   \iota_{\tau} = \arg \max_{j} \left\lvert \left[\boldsymbol{\Psi}^H  \mathbf{r}_{\tau-1}\right]_j \right\rvert, \label{index_max}
\end{equation}
where $\iota_{\tau}$ denotes the most relevant index in the $\tau$-th iteration corresponding to the near-field codebook with $j$ traversing all atoms. By retrieving the parameters in the dictionary, the estimated parameters $\hat{\theta}_{b,\tau}, \hat{\phi}_{b,\tau}, \hat{d}_{b,\tau}$ can be derived. Then, $\Omega_\tau$ and $\mathbf{A}_\tau$ can be updated as follows:
\begin{equation}
\Omega_{\tau}=\Omega_{\tau-1} \cup\left\{\iota_{\tau}\right\}, \quad \mathbf{A}_{\tau}=\left[\mathbf{A}_{\tau-1}, \mathbf{\Psi}\left(:, \iota_{\tau}\right)\right]. \label{codebook}
\end{equation}
Then, based on the Eq.~\eqref{codebook}, the channel gain of the corresponding path can be estimated by the least square (LS) estimation approach as follows:\vspace{-5pt}
\begin{equation}
    \boldsymbol{\hat{g}_{bc,\tau}}= \left(\mathbf{A}_{\tau}^{H} \mathbf{A}_{\tau}\right)^{-1} \mathbf{A}_{\tau}^{H} \mathbf{y}_u. \label{LS}
\end{equation}
Finally, the residual can be updated by eliminating the estimated path as follows:\vspace{-5pt}
\begin{equation}
    \mathbf{r}_\tau=\mathbf{y}_u-\mathbf{A}_{\tau} \boldsymbol{\hat{g}_{bc,\tau}}. \label{subtract}
\end{equation}
Such procedure iterates until the residual approaches a threshold $\epsilon $ expressed by $\left\lVert \mathbf{r}_\tau\right\rVert < \epsilon$ to derive $\left\{\hat{g}_{bc,l}, \hat{\theta}_{b,l}, \hat{\phi}_{b,l}, \hat{d}_{b,l}\right\}_{l=1}^{L} $. 
Based on the estimated parameters of multi-paths, locations of scatterers can be extracted in 3D Cartesian system. The location of $l$-th scatterer, denoted by $\mathbf{p}_l$, can be expressed as follows:\vspace{-5pt}
\begin{equation}
     \mathbf{p}_{l}=\mathbf{c}_t+\hat{d}_{b,l} \cdot\left[\begin{array}{c}\sin \hat{\theta}_{b,l} \cos \hat{\phi}_{b,l} \\ \sin \hat{\theta}_{b,l} \sin \hat{\phi}_{b,l} \\ \cos \hat{\theta}_{b,l}\end{array}\right], \label{scatterers}
\end{equation}
where $\mathbf{c}_t$ denotes the center of the BS antenna array. According to the locations of $L$ scatterers, the array response at the RIS side by inversely solving the location offset vector between the $l$-th scatterers and center of RIS as $\Delta \mathbf{p}_l = \mathbf{p}_{l} - \mathbf{c}_{r} = [\Delta x, \Delta y, \Delta z]^T$. Finally, the parameters at the RIS side can be computed as follows:\vspace{-5pt}
\begin{equation}
    \begin{cases}
        \hat{d}_{r,l} = \|\Delta \mathbf{p}_l\|;\\
    \hat{\theta}_{r,l} = \arccos(\Delta z / \hat{d}_{r,l});\\
    \hat{\phi}_{r,l} = \arctan(\Delta y/\Delta x).
    \end{cases} \label{25}
\end{equation} 
Next, the complete estimated channel between BS and RIS, denoted by $\hat{\mathbf{H}}_{br}$, can be reconstructed as follows:\vspace{-5pt}
\begin{equation}
\hat{\mathbf{H}}_{br} = \frac{1}{\sqrt{L}} \sum_{l=1}^{L} \hat{g}_{bc,l} \mathbf{b}_{r}(\hat{\theta}_{r,l}, \hat{\phi}_{r,l}, \hat{d}_{r,l}) \mathbf{b}_{b}^H(\hat{\theta}_{b,l}, \hat{\phi}_{b,l}, \hat{d}_{b,l}).  \label{reconstruction}
\end{equation}
The complete procedure of the proposed OMP based channel reconstruction algorithm is summarized as follows: Firstly, the overcomplete dictionary for the near-field channel is constructed previously by dividing the grid points. Then, the most relevant index $\iota_{\tau}$ can be derived by maximizing the inner product of residual and all atoms in $\boldsymbol{\Psi}$ in Eq.~\eqref{index_max}. According to $\iota_{\tau}$, the estimated angle and distance can be derived with the dictionary, followed by updating $\Omega_0$ and $\mathbf{A}_0$ in Eq.~\eqref{codebook}. Correspondingly, the channel gain can be extracted with LS method in Eq.~\eqref{LS}, so that the estimated component can be subtracted in residual in Eq.~\eqref{subtract} until the residual approaches a threshold. After deriving all propagation paths from $L$ scatterers, the location of them can be reconstructed by Eq.~\eqref{scatterers}, so that the parameters of the beam steering vector at the BS side can be derived by Eq.~\eqref{25}, with which the BS-RIS channel can be reconstructed. The detailed procedures are presented in \textbf{Algorithm 1}. {Its computational complexity depends on the number of BS antennas $N$, the number of resolvable paths $L$, and the total number of atoms in the dictionary $Q$, where $Q$ is given by $Q = \sum_{i=1}^{Q_\theta} \sum_{j=1}^{Q_\phi} Q_{d}(\theta_i, \phi_j)$. Specifically, in the matching step, calculating correlations requires $\mathcal{O}(N Q)$ per iteration, totaling $\mathcal{O}(L N Q)$. For LS estimation, the complexity over $L$ iterations sums to $\sum_{\tau=1}^{L} \mathcal{O}(N \tau^2) \approx \mathcal{O}(N L^3)$. The residual update step requires $\mathcal{O}(N \tau)$ operations per iteration, leading to a total complexity of $\mathcal{O}(N L^2)$. Therefore, since $Q \gg N, L$, the overall complexity is approximately $\mathcal{O}(L N Q + N L^3)$\footnote{Although the proposed scheme necessitates higher complexity than \cite{sensing_RIS1,sensing_RIS7}, the condition that the channel is completely known is not required. Hence, it exhibits superior robustness against dynamic BS-RIS multipath by dynamically reconstructing the channel.}. In contrast, traditional LS estimation directly estimates the full-dimensional BS-RIS channel and generally requires at least $M$ orthogonal pilot observations for an RIS with $M$ elements. The corresponding LS operation involves high-dimensional matrix inversion or pseudo-inversion, whose complexity scales rapidly with $M$.
}

\begin{algorithm}[t]
    \vspace{-5 pt}
    \caption{OMP based channel reconstruction algorithm} 
    \hspace*{0.02in} 
   \begin{algorithmic}[1]    
    \STATE{\bf Initialization: $\mathbf{r}_0=\mathbf{y}_u$, $\Omega_0=\emptyset$, $\mathbf{A}_0=\left\{\right\} $, $\tau=1$}
    \STATE Construct the near-field dictionary $\boldsymbol{\Psi}$ in Eq.~\eqref{dictionary}
    \WHILE {$\left\lVert \mathbf{r}_\tau\right\rVert > \epsilon$ }
    \STATE Derive $\iota_{\tau}$ by maximizing the inner product of residual and all atoms in $\boldsymbol{\Psi}$ in Eq.~\eqref{index_max}.
    \STATE {Retrieve the matched angle and distance from the column-index mapping of $\boldsymbol{\Psi}$, and update $\Omega_0$ and $\mathbf{A}_0$ in Eq.~\eqref{codebook}.}
    \STATE {Extract the channel gain with LS estimation method in Eq.~\eqref{LS} and update the residual $\mathbf{r}_{\tau}$ according to Eq.~\eqref{subtract}.}
    \STATE  $\tau=\tau+1$
    \ENDWHILE
    \STATE Calculate the locations of scatterers by Eq.~\eqref{scatterers}.
    \STATE Determine the parameters of the beam steering vector at the BS side by Eq.~\eqref{25}.
    \STATE Reconstruct the channel between BS and RIS by Eq.~\eqref{reconstruction}.
    \STATE{\bf Output:$\hat{\mathbf{H}}_{br}$}, $\left\{\hat{g}_{bc,l}, \hat{\theta}_{b,l}, \hat{\phi}_{b,l}, \hat{d}_{b,l}\right\}_{l=1}^{L} $
    \end{algorithmic}
\end{algorithm}

\subsubsection{Location Sensing at the RIS Side}
The sensed UE's location is the key to reconstruct the channel ${\rm h}_{ru}$ for enabling the autonomous control at RIS. For RIS-assisted communication scenario, the RIS is generally leveraged to construct the virtual LoS path to compensate the coverage of blind area. Hence, its operation region is generally fixed so that we assume that the location of UE is in a roughly active area defined as $\mathcal{W}=\left\{\left(x,y,z\right)| x_{min}\leq x\leq x_{max}, y_{min}\leq y\leq y_{max},z_{min}\leq z\leq \right. $ $\left.z_{max}\right\} $ that covers the coverage range of the RIS without loss of generality. We denote by $\overline{\mathbf{u}}$ the scanning point sampling from the active area $\mathcal{W}$, which contains $G$ sampling points. Generally, the sampling point can be designed as a multi-layer structure that the points with large sampling interval are firstly used for coarse localization, and then dividing the coarse location region into fine sampling points to decrease the searching time\cite{near_field_codebook3}. Investigating such performance gain is beyond the our scope, so we leverage the simplest exhaustive search scheme in this paper. For each scanning point, the optimal value of $\phi_{A,m}$, denoted by $\phi_{A,m}^*$, can be expressed as follows:\vspace{-5pt}
\begin{equation}
\phi_{A,m}^*=\frac{2 \pi}{\lambda}\left\|\overline{\mathbf{u}}-\mathbf{r}_{m}\right\| ~~(\bmod 2 \pi). \label{mod1}
\end{equation}
Also, the optimal value of $\phi_{R,m}$, denoted by $\phi_{R,m}^*$, can be expressed as follows:\vspace{-5pt}
\begin{equation}
 \phi_{R,m}^*=\frac{2 \pi}{\lambda}\left(\left\|\mathbf{c}-\mathbf{r}_{m}\right\|+\left\|\mathbf{r}_{m}-\overline{\mathbf{u}}\right\|-\left\lVert \mathbf{c} -\overline{\mathbf{u}} \right\rVert\right) ~~(\bmod 2 \pi).\label{mod2}
\end{equation}
The above results give the optimal phase shifts of RIS coefficients for both reflection and absorption modes. However, due to the limitation of the discrete phase shift, the real phase shifts cannot achieves optimal value, which only can be selected from the nearest value from the corresponding phase shift sets $\mathcal{P}_A $ and $\mathcal{P}_R $. Therefore, the phase shifts of elements in absorption and reflection modes can be expressed as follows:\vspace{-5pt}
\begin{equation}
    \begin{cases}
        \phi_{A,m}=\arg \min_{\phi \in \mathcal{P}_A}\left\lvert \phi_{A,m}^*-\phi\right\rvert;\\
        \phi_{R,m}=\arg \min_{\phi \in \mathcal{P}_R}\left\lvert \phi_{R,m}^*-\phi\right\rvert.
    \end{cases} \label{mod3}
\end{equation}
Hence, for the $m$-th element, the quantified phase shift error of the $m$-th element, denoted by $\delta_m$, can be expressed as follows:
\begin{equation}
    \delta_m=\left\lvert \phi_{i,m} -\phi_{i,m}^*\right\rvert,
\end{equation}
with $i \in \left\{A,R\right\} $, respectively, satisfying $\delta_m \in \left[0,\pi/P_R\right] $ and $\delta_m \in \left[0,\pi/P_A\right] $ for the elements in reflection and absorption modes, respectively. As the result, the energy contribution efficiency of the $m$-th element, denoted by $\eta_{m}$, can be expressed as $\eta_{m}=\cos\left(\eta_{m}\right)$. 
Then, for the elements in absorption mode, the received power indicated by the power indicator, denoted by $P_{A}$, can be expressed as follows:
\begin{equation}
P_{A}\left(\overline{\mathbf{u}}, \boldsymbol{\Theta}_{a}\right)=\left|\sum_{m \in \mathcal{J}} \eta_{m} e^{\jmath \phi_{A,m}} \cdot g_{ru, m} e^{-\jmath \frac{2 \pi}{\lambda}\left\|\mathbf{u}-\mathbf{r}_{m}\right\|}+n_{A,u} \right|^{2}, \label{SNR_A}
\end{equation}
The power of the received signal from the elements in reflection mode, denoted by $P_{R}\left(\overline{\mathbf{u}}, \boldsymbol{\Theta}_{r}\right)$, can be expressed as follows:
\begin{equation}
    \begin{aligned}
&P_{R}\left(\overline{\mathbf{u}}, \boldsymbol{\Theta}_{r}\right)\\
&=\left|g_{cu}e^{-\jmath \frac{2\pi}{\lambda} \left\lVert \mathbf{c} -\overline{\mathbf{u}} \right\rVert }+n_{R,u}\right.\\
&~~~~~~\left.+\sum_{m \in \mathcal{I}}\eta_{m} g_{rc,m}g_{ru,m} e^{\jmath \left(\phi_{R,m}-\frac{2 \pi}{\lambda}\left(\left\lVert \mathbf{r}_m -\mathbf{c} \right\rVert+\left\lVert \mathbf{r}_m -{\mathbf{u}} \right\rVert\right)\right)}\right|^{2}
,        \label{SNR_R}
\end{aligned}
\end{equation}
{To determine the mode of the elements, we define the potential contribution capability of absorption and reflection modes, denoted by $V_{A,m}$ and $V_{R,m}$, to characterize the contribution of the $m$-th element for the absorbed and reflected signals as follows:}
\begin{equation}
    \begin{cases}
        V_{A, m}={w_{A} \cdot\left|g_{ru,m}\right|} \cdot {\cos \left(\delta_{m}\right)};\\ V_{R, m}={w_{R} \cdot\left|g_{rc,m}g_{ru,m}\right|} \cdot \cos \left(\delta_{m}\right), \label{decision}
    \end{cases}
\end{equation}
where $w_{A}$ and $w_{R}$ are the weighting coefficients to balance the noise item of the receiver for absorption and reflection, respectively. {
The weighting coefficients $w_A$ and $w_R$ are used to normalize the different noise floors of the absorption and reflection sensing branches. They are not additional optimization variables requiring exact instantaneous noise knowledge. In practice, the noise powers of the two sensing branches can be obtained from hardware calibration or noise-only measurements. Therefore, we set
\begin{equation}
    w_i=\frac{1}{\sqrt{\hat{\sigma}^2_{i,u}+\epsilon_\sigma}},
    \quad i\in\{A,R\},
\end{equation}
where $\hat{\sigma}^2_{i,u}$ denotes the calibrated or estimated noise power and $\epsilon_\sigma$ is a small positive value for numerical stability. If the two branches have similar noise floors, $w_A$ and $w_R$ can be set equal, and the mode selection is mainly determined by the channel gain and phase quantization error.
} 

{{ To ensure the effectiveness of the fused result of UE's location, additional requirements should be fulfilled. First, the estimation accuracies of the absorption-mode and reflection-mode sensing results should be balanced, which determines the desired proportion of elements assigned to different modes. Second, the selected elements of the same mode should not be spatially over-concentrated. According to array signal processing theory, the lower bound of angle-estimation variance is inversely related to the effective array aperture. Therefore, if the elements assigned to one mode are concentrated in a small local region, the effective aperture of that mode becomes smaller and the corresponding sensing pattern may be distorted. 

{\color{blue} To avoid the circular dependence between the mode assignment and the SNR-based mode proportion, the reference SNRs $\gamma_A$ and $\gamma_R$ are determined before the adaptive mode-selection procedure. Specifically, at the beginning of each uplink sensing stage, the RIS first adopts a predefined temporary mode configuration. We denote by $\mathcal{I}_0$ and $\mathcal{J}_0$ the temporary sets of RIS elements operating in the reflection and absorption modes, respectively. The elements in the two sets are spatially interleaved over the RIS aperture to avoid a strongly localized reference aperture. Their cardinalities are set equal as $|\mathcal{I}_0|=|\mathcal{J}_0|=M_0$, where $M_0=M/2$ for the considered even number of RIS elements. The phase shifts during reference probing are also
preconfigured using a nominal reference position
$\mathbf{u}_{\mathrm{ref}}$, which can be selected as
the center of the RIS service region or the previously
estimated UE position. Specifically, the phase shifts
of both modes are determined according to
Eqs. (40)--(42), subject to the hardware constraints
of the absorption and reflection branches.
These phase configurations remain fixed during
the reference SNR measurements. Under this fixed reference configuration, the UE transmits a known pilot symbol before the adaptive mode assignment. We denote by $\widehat{P}^{\rm sig}_{A,0}$ and $\widehat{P}^{\rm sig}_{R,0}$ the measured pilot-signal powers of the absorption and reflection sensing branches, respectively, after pilot correlation. Based on the noise powers $\sigma_{A,u}^2$ and $\sigma_{R,u}^2$ defined previously, the reference SNRs of the two sensing branches are obtained as \begin{equation} \gamma_A = \frac{\widehat{P}^{\rm sig}_{A,0}} {\sigma_{A,u}^2}, \qquad \gamma_R = \frac{\widehat{P}^{\rm sig}_{R,0}} {\sigma_{R,u}^2}. \label{reference_SNR} \end{equation}
{\color{blue}
For the reflection branch, the direct UE-controller component is excluded from $\widehat{P}^{\rm sig}_{R,0}$ because it does not scale with the number of reflection-mode elements. Specifically, a short direct-link reference pilot is first received with the RIS-assisted reflection path disabled, from which the controller estimates the direct UE-controller component through pilot correlation. The predefined temporary configuration $\mathcal{I}_0/\mathcal{J}_0$ is then activated, and the previously estimated direct component is subtracted from the correlated reflection-branch observation to obtain the RIS-assisted reference signal power $\widehat{P}^{\rm sig}_{R,0}$. This reference probing is performed before the adaptive mode assignment, and the resulting $\gamma_A$ and $\gamma_R$ remain fixed during the current sensing stage.
}
Once obtained, $\gamma_A$ and $\gamma_R$ remain fixed during the subsequent adaptive mode-selection procedure of the current sensing stage. We further denote by $\hat{\gamma}_A$ and $\hat{\gamma}_R$ the sensing SNRs after the final numbers of absorption- and reflection-mode elements are determined, respectively. Due to the coherent addition of RIS elements, they approximately scale as \begin{equation} \hat{\gamma}_A \approx \left(\frac{M_a}{M_0}\right)^2\gamma_A, \qquad \hat{\gamma}_R \approx \left(\frac{M_r}{M_0}\right)^2\gamma_R. \label{scaled_SNR} \end{equation} Based on the Fisher information matrix theory, the Cramer-Rao lower bound (CRB) of location estimation is inversely related to the sensing SNR. Therefore, balancing the sensing qualities of the two branches, i.e., $\hat{\gamma}_A\approx\hat{\gamma}_R$, leads to \begin{equation} \frac{M_a}{M_r} = \sqrt{\frac{\gamma_R}{\gamma_A}}. \label{proportion} \end{equation} Hence, Eq.~\eqref{proportion} determines only the desired numbers of absorption- and reflection-mode elements based on the SNRs measured under the fixed reference configuration. The subsequent spatially stratified selection according to $\kappa_m$ determines which specific RIS elements are assigned to the two modes. Therefore, the practical procedure follows a fixed reference probing, SNR measurement, mode-proportion calculation, and adaptive element assignment sequence, without requiring any iterative solution between the SNR estimation and the current mode assignment. }

Then, to preserve the effective apertures of both modes, we divide the overall RIS array into $K$ sub-arrays, where the set of element indices in the $k$-th sub-array is denoted by $\mathcal{S}_k$. For the $k$-th sub-array, the number of absorption-mode elements is calculated as \begin{equation} n_{A,k}=\left\lfloor \frac{M \sqrt{\gamma_R}}{K\left(\sqrt{\gamma_R}+\sqrt{\gamma_A}\right) }\right\rceil . \label{A_number} \end{equation} To further avoid local concentration within each sub-array, $\mathcal{S}_k$ is divided into several smaller spatial cells $\{\mathcal{B}_{k,b}\}_{b=1}^{B_k}$. The number of absorption-mode elements in the $b$-th spatial cell is determined by \begin{equation} n_{A,k,b} = \left\lfloor \frac{|\mathcal{B}_{k,b}|}{|\mathcal{S}_k|} n_{A,k} \right\rceil, \quad b=1,\cdots,B_k, \end{equation} with a rounding adjustment to ensure $\sum_{b=1}^{B_k} n_{A,k,b}=n_{A,k}$. Then, within each spatial cell, the elements are ranked according to the normalized mode-preference metric, and the $n_{A,k,b}$ elements with stronger absorption preference are assigned to the absorption mode. The remaining elements are assigned to the reflection mode. This spatially stratified selection prevents the selected elements of the same mode from being concentrated in a local corner and helps preserve the effective apertures of both sensing branches. 

{\color{blue}
It should be emphasized that the above sub-array and spatial-cell divisions are logical partitions used only to constrain the binary mode assignment during the uplink sensing stage. They do not force the elements within the same sub-array or spatial cell to share a common phase shift. For each selected element, the absorption-mode or reflection-mode phase shift is still independently determined according to its physical location $\mathbf{r}_m$ through Eqs.~\eqref{mod1}-\eqref{mod3}. Therefore, increasing $K$ does not directly create a piecewise-constant phase profile or interrupt the near-field spherical phase compensation.

Nevertheless, an excessively fine partition is undesirable. When each sub-array or spatial cell contains only a few elements, the integer rounding in $n_{A,k}$ and $n_{A,k,b}$ becomes dominant and the ranking according to $\kappa_m$ has little selection freedom. Consequently, each sensing branch may effectively operate with an overly thinned and irregular aperture, which can reduce the coherent sensing gain and increase spatial ambiguity. The constraints in Eqs.~\eqref{K_constraint} and \eqref{K_max} are introduced to avoid this regime. More importantly, the partition parameter $K$ is only used for the uplink mode-diversity sensing procedure. During the downlink transmission, all RIS elements are switched to the reflection mode and their phase shifts are configured element by element according to the estimated UE location. Hence, the proposed sub-array partition does not affect the full-aperture near-field focusing phase profile used for downlink communication.
}

{\color{blue}
To further clarify the selection of the number of sub-arrays, we first define the desired proportions of absorption-mode and reflection-mode elements, denoted by $\eta_A$ and $\eta_R$, respectively, as
\begin{equation}
    \eta_A
    =
    \frac{M_a}{M}
    =
    \frac{\sqrt{\gamma_R}}
    {\sqrt{\gamma_R}+\sqrt{\gamma_A}},
~~
    \eta_R
    =
    \frac{M_r}{M}
    =
    \frac{\sqrt{\gamma_A}}
    {\sqrt{\gamma_R}+\sqrt{\gamma_A}},
    \label{mode_ratio}
\end{equation}
where $\eta_A+\eta_R=1$. The role of $K$ is to impose spatial stratification on the mode assignment so that the elements belonging to the same mode are not concentrated in a small region of the RIS. However, an excessively large $K$ leaves too few elements in each sub-array, making the integer rounding of the desired mode proportion dominant and reducing the degree of freedom for contribution-based mode selection.

To avoid such an over-fine partition, we denote by $N_{\min}$ the minimum number of elements of each mode required in one sub-array to retain sufficient local mode-selection freedom. Since each equally sized sub-array contains $M/K$ elements, $K$ should satisfy
\begin{equation}
    \frac{M}{K}\eta_A\geq N_{\min},
    \qquad
    \frac{M}{K}\eta_R\geq N_{\min}.
    \label{K_constraint}
\end{equation}
Accordingly, we denote by $K_{\max}$ the maximum allowable number of sub-arrays, which is given by
\begin{equation}
    K_{\max}
    =
    \left\lfloor
    \frac{M}{N_{\min}}
    \min\left(\eta_A,\eta_R\right)
    \right\rfloor.
    \label{K_max}
\end{equation}

There is no universal closed-form optimal $K$ because its preferred value depends on the RIS size, sensing SNRs, phase-shift resolution, and propagation geometry. Therefore, for a specific deployment, $K$ can be selected offline by evaluating the localization performance over a representative set of channel and noise realizations. Specifically, let $N_{\rm eva}$ denote the number of realizations used for offline evaluation, and let $\hat{\mathbf{u}}^{(q)}(K)$ and $\mathbf{u}^{(q)}$ denote the estimated and actual UE locations in the $q$-th realization, respectively. Then, the preferred number of sub-arrays is then determined by minimizing the empirical localization MSE as
\begin{equation}
    K^{*}
    =
    \arg\min_{1\leq K\leq K_{\max}}
    \frac{1}{N_{\rm eva}}
    \sum_{q=1}^{N_{\rm eva}}
    \left\|
    \hat{\mathbf{u}}^{(q)}(K)
    -
    \mathbf{u}^{(q)}
    \right\|_2^2,
    \label{K_opt}
\end{equation}
where only the values of $K$ that permit an approximately uniform spatial partition of the RIS are considered. Since this one-dimensional search is performed offline using representative operating conditions, it does not introduce additional per-slot sensing complexity.
}

The normalized contribution capability, denoted by $\widetilde{V}_{i,m}$ with $i\in\{A,R\}$, is defined as \begin{equation} \widetilde{V}_{i,m} = \frac{V_{i,m}} {\frac{1}{|\mathcal{S}_k|}\sum_{j\in\mathcal{S}_k}V_{i,j}}. \end{equation} This normalization avoids the case where the mode decision is dominated by the average gain difference between the absorption and reflection branches. Then, the mode-selection decision variable for the $m$-th element is defined as $\kappa_m=\widetilde{V}_{R,m}-\widetilde{V}_{A,m}$. }According to the value of $\kappa_m$, there are the following cases: }

\textbf{Case 1: $\kappa_m \gg 0$} This implies that the energy efficiency of this element as reflection mode is much larger than that as absorption mode, exhibiting strong signal strength and small phase quantization error when it is configured to reflection mode. Hence, such element should be determined as reflection mode with $\omega_m=1$.

\textbf{Case 2: $\kappa_m \approx 0$} This implies that the contribution of this element to both modes is almost the same, or the phase error of both modes is very large. Hence, this element can be determined as an arbitrary mode considering the phase shift error. 

\textbf{Case 3: $\kappa_m \ll 0$} This implies that the energy efficiency of this element as absorption mode is much larger than that as reflection mode, exhibiting strong signal strength and small phase quantization error when it is configured to absorption mode. Hence, such element should be determined as absorption mode with $\omega_m=0$.

Then, by iterating all sampling point, the sensing results of the UE's location can be determined as follows:
\begin{equation}
    \begin{cases}
      \hat{\mathbf{u}}_A = \arg \max_{\overline{\mathbf{u}} \in \mathcal{W}} P_{A}\left(\overline{\mathbf{u}}, \boldsymbol{\Theta}_{a}\right);\\
      \hat{\mathbf{u}}_R = \arg \max_{\overline{\mathbf{u}} \in \mathcal{W}} P_{R}\left(\overline{\mathbf{u}}, \boldsymbol{\Theta}_{r}\right),
    \end{cases} \label{two-estimated}
\end{equation}
{\color{blue}
Before fusing the two sensing results, it is necessary to distinguish the reliability of the selected sensing peak from the local curvature around this peak. Under the LoS-dominated RIS-UE propagation condition considered in this paper, when the scanning point approaches the true UE location, the corresponding near-field spherical-wave phase profile is matched over the large RIS aperture. Consequently, the dominant LoS component can be coherently accumulated across the RIS elements. In contrast, additional reflected components with mismatched angle-distance phase profiles are generally only partially coherent over the aperture and therefore tend to generate weaker or more dispersed responses. Nevertheless, such near-field spatial selectivity cannot guarantee correct peak identification in an arbitrary rich-multipath environment. In particular, a strong specular reflection may behave as a virtual source and generate a sharp but incorrect local maximum. Therefore, the Hessian matrix alone should not be used to determine whether a selected peak is reliable.

For notational simplicity, in the following, $P_i(\overline{\mathbf{u}})$ with $i\in\{A,R\}$ denotes $P_A(\overline{\mathbf{u}},\boldsymbol{\Theta}_a)$ for $i=A$ and $P_R(\overline{\mathbf{u}},\boldsymbol{\Theta}_r)$ for $i=R$, respectively. For the sensing result $\hat{\mathbf{u}}_i$, we first define a guard region around the selected peak as
\begin{equation}
    \mathcal{N}_i
    =
    \left\{
    \overline{\mathbf{u}}\in\mathcal{W}
    \left|
    \left\|
    \overline{\mathbf{u}}-\hat{\mathbf{u}}_i
    \right\|_2
    \leq r_g
    \right.
    \right\},
    \quad i\in\{A,R\},
\end{equation}
where $r_g>0$ denotes the guard-region radius and can be selected according to the spatial resolution of the scanning grid. Then, the peak-dominance ratio of the $i$-th sensing branch, denoted by $\Gamma_i$, is defined as
\begin{equation}
    \Gamma_i
    =
    \frac{P_i(\hat{\mathbf{u}}_i)}
    {\displaystyle
    \max_{\overline{\mathbf{u}}\in
    \mathcal{W}\setminus\mathcal{N}_i}
    P_i(\overline{\mathbf{u}})},
    \quad i\in\{A,R\}.
    \label{peak_reliability}
\end{equation}
The metric $\Gamma_i$ characterizes how distinguishable the selected peak is from its strongest competing peak rather than directly guaranteeing that the selected peak corresponds to the true UE location. We further define the reliability indicator of the $i$-th sensing branch, denoted by $b_i$, as
\begin{equation}
    b_i=
    \begin{cases}
        1, & \Gamma_i\geq\tau_{\Gamma};\\
        0, & \Gamma_i<\tau_{\Gamma},
    \end{cases}
    \quad i\in\{A,R\},
    \label{reliability_indicator}
\end{equation}
where $\tau_{\Gamma}>1$ denotes the predefined peak-dominance threshold.

In addition to the peak-dominance test, the two sensing branches provide a mode-dependent consistency check because the absorption and reflection modes employ different phase-compensation relationships. We define the cross-mode location difference, denoted by $d_{AR}$, as
\begin{equation}
    d_{AR}
    =
    \left\|
    \hat{\mathbf{u}}_A-
    \hat{\mathbf{u}}_R
    \right\|_2,
    \label{cross_mode_distance}
\end{equation}
where $\hat{\mathbf{u}}_A$ and $\hat{\mathbf{u}}_R$ have been obtained from Eq.~\eqref{two-estimated}. Let $\tau_d>0$ denote the consistency threshold, which can be selected according to the spatial scanning resolution and the required localization accuracy. When both sensing branches satisfy $b_A=b_R=1$, the two sensing results are regarded as mutually consistent only if $d_{AR}\leq\tau_d$.

After the above reliability screening, the Hessian matrix is only used to characterize the local curvature around an accepted sensing peak. For the sensing result $\hat{\mathbf{u}}_i$ with $i\in\{A,R\}$, the Hessian matrix, denoted by $\mathbf{H}_i$, is calculated as
\begin{equation}
    \mathbf{H}_{i}
    =
    -\left.
    \nabla^{2}\ln P_i(\mathbf{u})
    \right|_{\mathbf{u}=\hat{\mathbf{u}}_i}.
\end{equation}
When $\hat{\mathbf{u}}_i$ corresponds to a reliable local maximum, a sharper local peak generally produces a larger curvature and therefore provides a higher local confidence for weighted fusion. However, the estimated Hessian may still become indefinite or ill-conditioned due to noise and finite scanning resolution. To ensure numerical stability, we first symmetrize $\mathbf{H}_i$ and then project it onto the positive-definite cone by replacing any eigenvalue smaller than a small positive regularization parameter $\epsilon_H$ with $\epsilon_H$. The resulting regularized Hessian matrix is denoted by $\widetilde{\mathbf{H}}_i$.

When both sensing branches are reliable and mutually consistent, i.e., $b_A=b_R=1$ and $d_{AR}\leq\tau_d$, the final estimated UE location $\hat{\mathbf{u}}$ is obtained by Hessian-based weighted least squares fusion as
\begin{equation}
    \hat{\mathbf{u}}
    =
    \left(
    \widetilde{\mathbf{H}}_A+
    \widetilde{\mathbf{H}}_R
    \right)^{-1}
    \left(
    \widetilde{\mathbf{H}}_A\hat{\mathbf{u}}_A+
    \widetilde{\mathbf{H}}_R\hat{\mathbf{u}}_R
    \right).
    \label{fusion}
\end{equation}
If only the absorption sensing branch is reliable, i.e., $b_A=1$ and $b_R=0$, we set $\hat{\mathbf{u}}=\hat{\mathbf{u}}_A$. Similarly, if only the reflection sensing branch is reliable, i.e., $b_A=0$ and $b_R=1$, we set $\hat{\mathbf{u}}=\hat{\mathbf{u}}_R$. If both branches are unreliable, or if $b_A=b_R=1$ but $d_{AR}>\tau_d$, the current sensing result is regarded as ambiguous and is not used to update the beamforming configuration. In this case, an additional sensing opportunity can be invoked before the subsequent beamforming update.

It should be emphasized that the above reliability screening mitigates the risk of directly fusing ambiguous multipath-induced peaks, but does not eliminate the fundamental identifiability limitation under arbitrary severe multipath propagation. Specifically, if a sufficiently strong specular NLoS component behaves as a virtual source and generates the same false location in both sensing branches, neither local Hessian information nor cross-mode consistency alone can guarantee identification of the true UE location. Resolving such a case would require explicit multipath separation or joint path estimation, which is beyond the LoS-dominated RIS-UE channel model considered in this work.
}

{\color{blue}
The mode-diversity enhanced sensing algorithm is summarized as follows. Firstly, for each scanning point, the candidate-dependent geometric distances and corresponding ideal phase shifts are calculated using the near-field propagation model. Then, the ideal phase shifts are determined by Eqs.~\eqref{mod1} and \eqref{mod2}, followed by Eq.~\eqref{mod3} to determine the actual phase shifts under practical discrete-phase constraints. Based on Eq.~\eqref{decision}, the contribution parameters are calculated to determine the preferred mode of each RIS element according to \textbf{Cases 1--3}. The desired proportion of elements in the two modes is then calculated, followed by the spatially stratified mode-selection scheme to determine the final element modes according to $\kappa_m$. After mode determination, all scanning points $\overline{\mathbf{u}}\in\mathcal{W}$ are tested to obtain the two candidate sensing results $\hat{\mathbf{u}}_A$ and $\hat{\mathbf{u}}_R$ according to Eq.~\eqref{two-estimated}. Their peak dominance and cross-mode consistency are subsequently evaluated by Eqs.~\eqref{peak_reliability}--\eqref{cross_mode_distance}. Finally, only reliable sensing results are used to determine the UE location, while Hessian-based weighted least squares fusion in Eq.~\eqref{fusion} is performed when both sensing branches are reliable and mutually consistent. The complete procedure is summarized in \textbf{Algorithm 2}.
}

{The complexity of the proposed scheme should be interpreted from both computational and implementation perspectives. Compared with hologram-based self-controlled RIS\cite{sensing_RIS1,sensing_RIS7}, the proposed scheme introduces additional RIS-side computation for mode selection and sensing-result fusion requiring a computational complexity of $\mathcal{O}(G M \log M)$, but it is more suitable for low-resolution near-field RIS because the reflection/absorption mode diversity can mitigate discrete-phase quantization-induced sensing degradation. In addition, hologram-based RIS usually requires simultaneous BS-RIS-UE illumination to form the microwave hologram, which imposes tighter synchronization and calibration requirements. Compared with sensor-integrated RIS\cite{sensing_RIS2,sensing_RIS3}, the proposed scheme directly obtains RF-domain observations related to the RIS-UE channel response from the pilot signals, while sensor-integrated designs usually require an additional mapping from environmental or posture sensing parameters to channel/beamforming parameters. Therefore, the proposed framework trades moderate RIS-side computation for improved robustness under discrete phase shifts and reduced sensing-to-channel mapping complexity.
}

Although this paper focuses on a single-user TDD setting, the proposed architecture can be extended to multi-user scenarios when orthogonal pilot resources are assigned to different users. Specifically, users may transmit pilots over different time slots, frequency resources, or orthogonal pilot sequences. After pilot separation, the RIS controller can obtain the user-specific sensing observations and then apply the proposed mode-diversity enhanced sensing algorithm to estimate the location of each user. In this case, the sensing overhead and RIS-side processing complexity approximately scale linearly with the number of users. For dense simultaneous multi-user cases with non-orthogonal or overlapped pilots, additional multi-user separation is required, such as pilot-code correlation, successive interference cancellation, or sparse recovery over a multi-user location dictionary. The joint design of dense multi-user sensing, RIS mode selection, and multi-user beamforming is an important extension, but it is beyond the scope of this paper.

\vspace*{0.4cm}
\begin{algorithm}[t]
    \caption{Mode-diversity enhanced sensing algorithm} 
    \hspace*{0.02in} 
    \begin{algorithmic}[1]

    {\color{blue}
    \STATE Configure the predefined temporary element sets 
    $\mathcal{I}_0$ and $\mathcal{J}_0$ with 
    $|\mathcal{I}_0|=|\mathcal{J}_0|=M_0$.
    
    \STATE Obtain the reference SNRs $\gamma_A$ and $\gamma_R$ 
    according to Eq.~\eqref{reference_SNR}, and determine the desired 
    mode proportion by Eq.~\eqref{proportion}.
    }

    \FOR{each scanning point $\overline{\mathbf{u}}\in\mathcal{W}$}
        \FOR{$m=1,\ldots,M$}
            \STATE Determine the ideal and discrete phase shifts by 
            Eqs.~\eqref{mod1}--\eqref{mod3}, and calculate the contribution 
            metric according to Eq.~\eqref{decision}.
        \ENDFOR
        
        \FOR{$k=1,\ldots,K$}
            \STATE Determine the required number of absorption-mode elements 
            according to Eq.~\eqref{A_number} and the spatial-cell allocation rule.
            \STATE Rank the elements according to $\kappa_m$ and determine their modes.
        \ENDFOR
        
        \STATE Calculate the sensing powers 
        $P_A(\overline{\mathbf{u}},\boldsymbol{\Theta}_a)$ and 
        $P_R(\overline{\mathbf{u}},\boldsymbol{\Theta}_r)$.
    \ENDFOR

    {\color{blue}
    \STATE Obtain $\hat{\mathbf{u}}_A$ and $\hat{\mathbf{u}}_R$ 
    according to Eq.~\eqref{two-estimated}.
    
    \STATE Evaluate the peak reliability and cross-mode consistency 
    according to Eqs.~\eqref{peak_reliability}--\eqref{cross_mode_distance}.
    
    \IF{$b_A=b_R=1$ and $d_{AR}\leq\tau_d$}
        \STATE Obtain $\hat{\mathbf{u}}$ by Eq.~\eqref{fusion}.
    \ELSIF{$b_A=1$ and $b_R=0$}
        \STATE Set $\hat{\mathbf{u}}=\hat{\mathbf{u}}_A$.
    \ELSIF{$b_A=0$ and $b_R=1$}
        \STATE Set $\hat{\mathbf{u}}=\hat{\mathbf{u}}_R$.
    \ELSE
        \STATE Declare the current sensing result as ambiguous.
    \ENDIF
    
    \STATE{\bf Output: $\hat{\mathbf{u}}$ when a reliable sensing result is available.}
    }

    \end{algorithmic}
\end{algorithm}

    \vspace{-20pt}  
\subsection{Asymptotic Analysis of Mode Diversity Gain}
{To theoretically reveal the compensation effect of the proposed mode selection strategy on phase quantization errors, this subsection conducts an asymptotic analysis for large-scale array scenarios. For physically intuitive closed-form results, two assumptions are adopted. First, under the \textbf{Uniform Distribution Assumption}, the ideal phase requirements of RIS elements on the reflection and absorption paths are determined by different geometric relationships, i.e., pointing to the user and the RIS controller, respectively. For a large-scale RIS, these two phase requirements can be regarded as statistically independent. Thus, for a mode with $P_i$ discrete phases, $i\in\{R,A\}$, the absolute phase quantization error $|\delta_i|$ is modeled as an independent uniformly distributed variable over $[0,\Delta_i]$, where $\Delta_i=\pi/P_i$ denotes the maximum error. Second, under the \textbf{Equal Gain Assumption}, the normalized channel gains of the reflection and absorption links are assumed to be comparable, so that the effect of phase quantization can be isolated from path-loss imbalance. Furthermore, we consider the Uniform Spherical Wave (USW) region in the near field, where all array elements have the same amplitude but exhibit nonlinear phase distributions~\cite{USW}.}

Under these conditions, according to the decision criterion in Eq.~\eqref{decision}, the mode selection process mathematically degenerates to selecting the mode with the smaller phase error on an element-wise basis. To intuitively quantify the diversity gain, we assume that both modes possess the same quantization level, i.e., $P_R = P_A = P$. Thus, the corresponding error bound, denoted by $\Delta$, can be expressed as $\Delta = \pi/P$. {Consequently, the effective phase error after mode selection, denoted by $\delta_{\text{eff}}$, can be modeled as the minimum of two independent and identically distributed (i.i.d.) variables, i.e., $\delta_{\text{eff}} = \min(|\delta_R|, |\delta_A|)$.} Based on order statistics theory, the Cumulative Distribution Function (CDF) of $\delta_{\text{eff}}$, denoted by $F_{\text{eff}}(z)$, is given by:
\begin{equation}
F_{\text{eff}}(z) = 1 - \left(1 - F_{|\delta|}(z)\right)^2 = 1 - \left(1 - \frac{z}{\Delta}\right)^2, \quad 0 \le z \le \Delta,
\end{equation}
where $z=\delta_{\text{eff}}$. The corresponding Probability Density Function (PDF), denoted by $f_{\text{eff}}(z)$, can be expressed as:
\begin{equation}
f_{\text{eff}}(z) = \frac{d}{dz}F_Z(z) = \frac{2}{\Delta}(1 - \frac{z}{\Delta}) = \frac{2}{\Delta} - \frac{2z}{\Delta^2}, \quad 0 \le z \le \Delta.    
\end{equation}
This indicates that after mode selection, the probability density of the error distribution is skewed towards zero, implying that the probability of small errors significantly increases. Based on this distribution, the expected value of the effective phase error is calculated as follows:
\begin{equation}
    E[\delta_{\text{eff}}] = \int_0^\Delta z \cdot f_{\text{eff}}(z) dz = \frac{\Delta}{3}.
\end{equation}
Compared to the average error of a single mode, $E[|\delta|] = \Delta/2$, the proposed strategy reduces the average phase deviation by 33.3\%. {The exact expected gain for a conventional single-mode scheme with a phase error bound $\Delta = \pi/2^D$, denoted by $\bar{G}_{\text{single}}$, is calculated as:
\begin{equation}
    \bar{G}_{\text{single}} = \mathbb{E}[\cos\delta] = \int_0^\Delta \cos(z) \frac{1}{\Delta} dz = \frac{\sin\Delta}{\Delta}. \label{exact_single}
\end{equation}
For the proposed dual-mode scheme, using the effective error distribution $f_{\text{eff}}(z) = \frac{2}{\Delta} - \frac{2z}{\Delta^2}$, the exact expected gain, denoted by $\bar{G}_{\text{dual}}$, is derived as:
\begin{equation}
    \bar{G}_{\text{dual}} = \int_0^\Delta \cos(z) \left(\frac{2}{\Delta} - \frac{2z}{\Delta^2}\right) dz = \frac{2(1-\cos\Delta)}{\Delta^2}. \label{exact_dual}
\end{equation}

To mathematically quantify the soft improvement in bits, we define $\Delta_{\text{eq}}$ as the equivalent phase error bound a single-mode scheme would need to achieve the exact same gain as our dual-mode scheme (i.e., satisfying $\frac{\sin\Delta_{\text{eq}}}{\Delta_{\text{eq}}} = \bar{G}_{\text{dual}}$). The equivalent bit improvement is then given by $\Delta D = \log_2\left(\frac{\Delta}{\Delta_{\text{eq}}}\right)$. As the hardware quantization resolution increases ($\Delta \to 0$), the precise ratio $\Delta / \Delta_{\text{eq}}$ asymptotically converges to $\sqrt{2}$, making $\Delta D \to \log_2(\sqrt{2}) = 0.5$ bits. This indicates that the proposed mode-diversity mechanism can reduce the effective phase-quantization error by exploiting two mode-dependent discrete phase spaces, leading to an equivalent ``soft'' quantization-accuracy improvement of about 0.5 bit under the balanced two-mode analytical model.} 

{\color{blue}
The approximately 0.5-bit result corresponds to the balanced case where the two sensing branches have comparable effective gains and therefore approximately equal mode proportions. It should be noted that the actual mode-selection algorithm normalizes the element-wise contribution metrics within each sub-array before calculating $\kappa_m$. Hence, under the USW assumption, a common branch-wise amplitude scaling does not directly bias the element ranking after normalization. Instead, unequal reflection and absorption gains mainly affect the desired mode proportion through the reference SNR ratio in Eq.~\eqref{proportion}. When $\gamma_A\approx\gamma_R$, the two modes are assigned comparable numbers of elements, and when the integer-allocation effect is negligible the constrained mode assignment approaches the balanced two-mode analytical model considered above. As the branch-gain imbalance increases, the weaker sensing branch is allocated more elements to compensate for its lower reference SNR, while the stronger branch is allocated fewer elements. Consequently, the resulting mode allocation becomes increasingly imbalanced, reducing the opportunity to exploit the complementary phase-quantization errors of the two sensing modes. In the strongly imbalanced limit, almost all elements are assigned to one mode and the proposed mode-diversity mechanism degenerates toward single-mode sensing. Therefore, the approximately 0.5-bit result should be interpreted as a balanced effective-gain reference rather than a universal practical gain.
}

\vspace{-15 pt}
\subsection{Downlink Design}
With the reconstructed channel parameters and UE's locations, the active beamforming at BS and passive beamforming at RIS can be designed in the downlink. To endow the RIS with autonomous control ability, we propose a decentralized downlink beamforming scheme based on previous side information.

The target of active beamforming at BS is to focus the signal energy on the RIS as strongly as possible. According to the derived parameters in Eq.~\eqref{reconstruction}, the signal propagated from the BS to RIS mainly depends on the $L$ scatterers as the LoS path is blocked. Hence, the BS beamforming vector $\mathbf{w}$ need to align with the steering vector $\mathbf{b}_{b}$ of these paths. To maximize the strength of the received signal at RIS, we leverage the maximum ratio transmission (MRT) scheme. Based on the estimated parameters $\left\{\hat{g}_{bc,l}, \hat{\theta}_{b,l}, \hat{\phi}_{b,l}, \hat{d}_{b,l}\right\}_{l=1}^{L} $, considering the characteristics of near-field spherical waves, the optimal beamforming vector $\mathbf{w}$ can be designed to distribute the transmission power among these strong scatterers as follows:
\begin{equation}
    \mathbf{w} = \eta \frac{\sum_{l=1}^{L} \hat{g}_{bc,l}^H \mathbf{b}_{b}(\hat{\theta}_{b,l}, \hat{\phi}_{b,l}, \hat{d}_{b,l})}{\left\| \sum_{l=1}^{L} \hat{g}_{bc,l}^H \mathbf{b}_{b}(\hat{\theta}_{b,l}, \hat{\phi}_{b,l}, \hat{d}_{b,l}) \right\|},
\end{equation}
where $\eta$ is the power normalization factor to achieve $\|\mathbf{w}\|^2 = 1$. The target of RIS is to establish a virtual LoS link from the scatterers to the UE with all elements being in reflection mode. This requires RIS to simultaneously accomplish two tasks. One is to compensate the incident wave phase from BS to RIS through scatterers while the other is to focus the signal on the UE's location $\hat{\mathbf{u}}$. In specific, we define $\mathbf{v} \in \mathbb{C}^{M \times 1}$ as the composite signal arrived at the RIS array, expressed by $\mathbf{v} \triangleq \hat{\mathbf{H}}_{br} \mathbf{w}$. Then, the arrived signal at the $m$-th element can be expressed as follows:
\begin{equation}
    [\mathbf{v}]_m = \frac{1}{\sqrt{L}} \sum_{l=1}^{L} {\hat{g}_{bc,l}}\cdot {[\mathbf{b}_{r}]_m} \cdot {\left( \mathbf{b}_{b}^H \mathbf{w} \right)}.
\end{equation}
Hence, the optimal phase shift that compensate the phase from two paths can be designed as follows:
\begin{equation}
    \phi_{R,m}^*=  \frac{2\pi}{\lambda} \|\mathbf{r}_m - \hat{\mathbf u}\| - \angle\left( \sum_{l=1}^{L} {\hat{g}_{bc,l}}\cdot {[\mathbf{b}_{r}]_m} \cdot {\left( \mathbf{b}_{b}^H \mathbf{w} \right)}\right).
\end{equation}
According to the discrete phase shift set, the reflected coefficients can be determined as follows:
\begin{equation}
\phi_{R,m}= \arg \min_{\phi \in \mathcal{P}_R}\left\lvert \phi_{R,m}^*-\phi\right\rvert.   
\end{equation}

The above derivation presents the complete sensing and communication design principle. In each time slot, the channel reconstruction and UE's location sensing is firstly performed to capture the necessitated priori information for beamforming design, and then followed by decentralized control to endow the RIS with autonomy.

\begin{figure}[t]
    \centerline{\includegraphics[width=6.5cm]{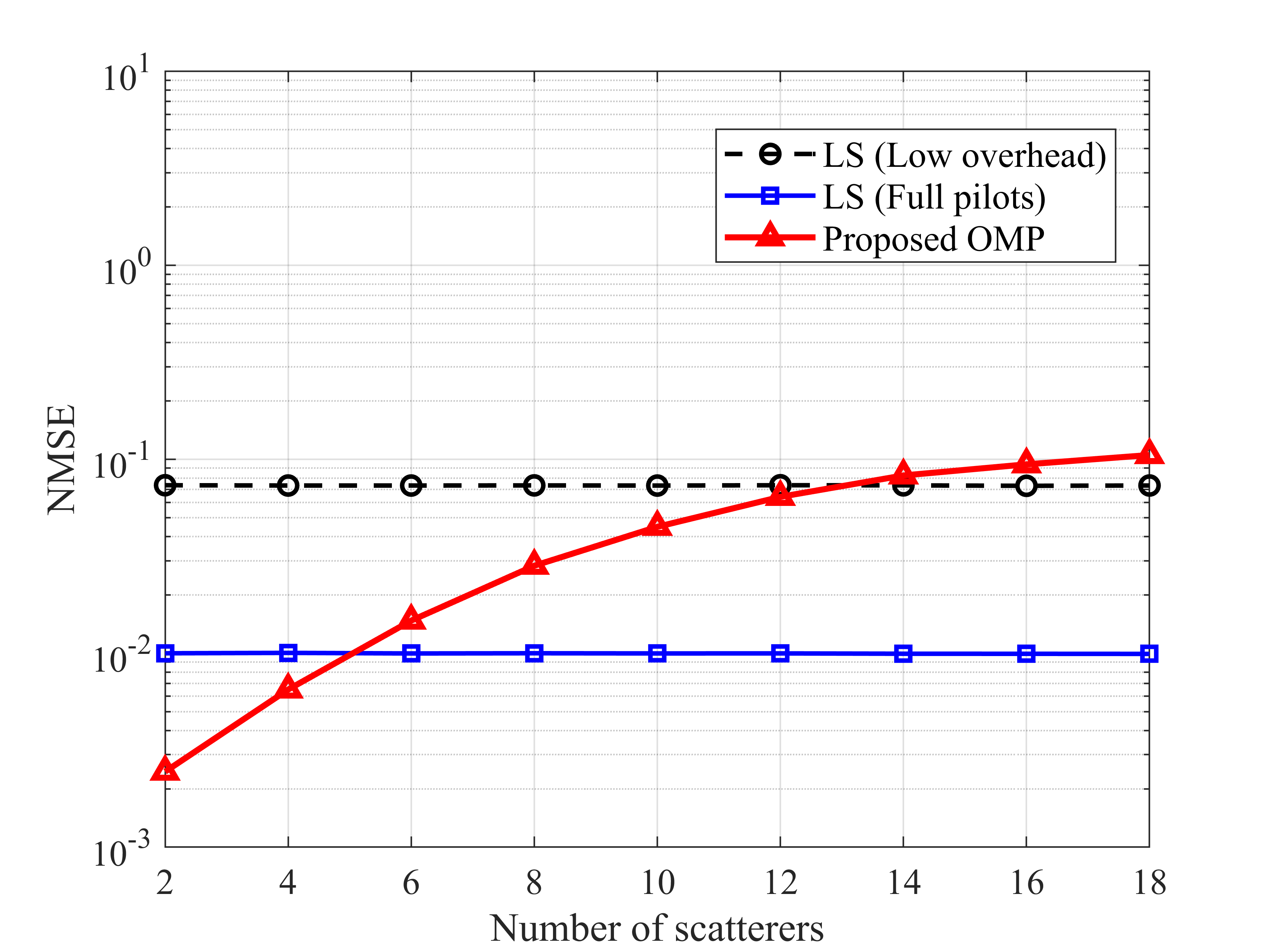}}
        \caption{Channel reconstruction normalized mean squared error (NMSE) versus the number of scatterers ($L$) using the proposed OMP algorithm.}
        \label{OMP}
        \vspace{-15 pt}
\end{figure}

\begin{figure}[t]
    \centerline{\includegraphics[width=6.5cm]{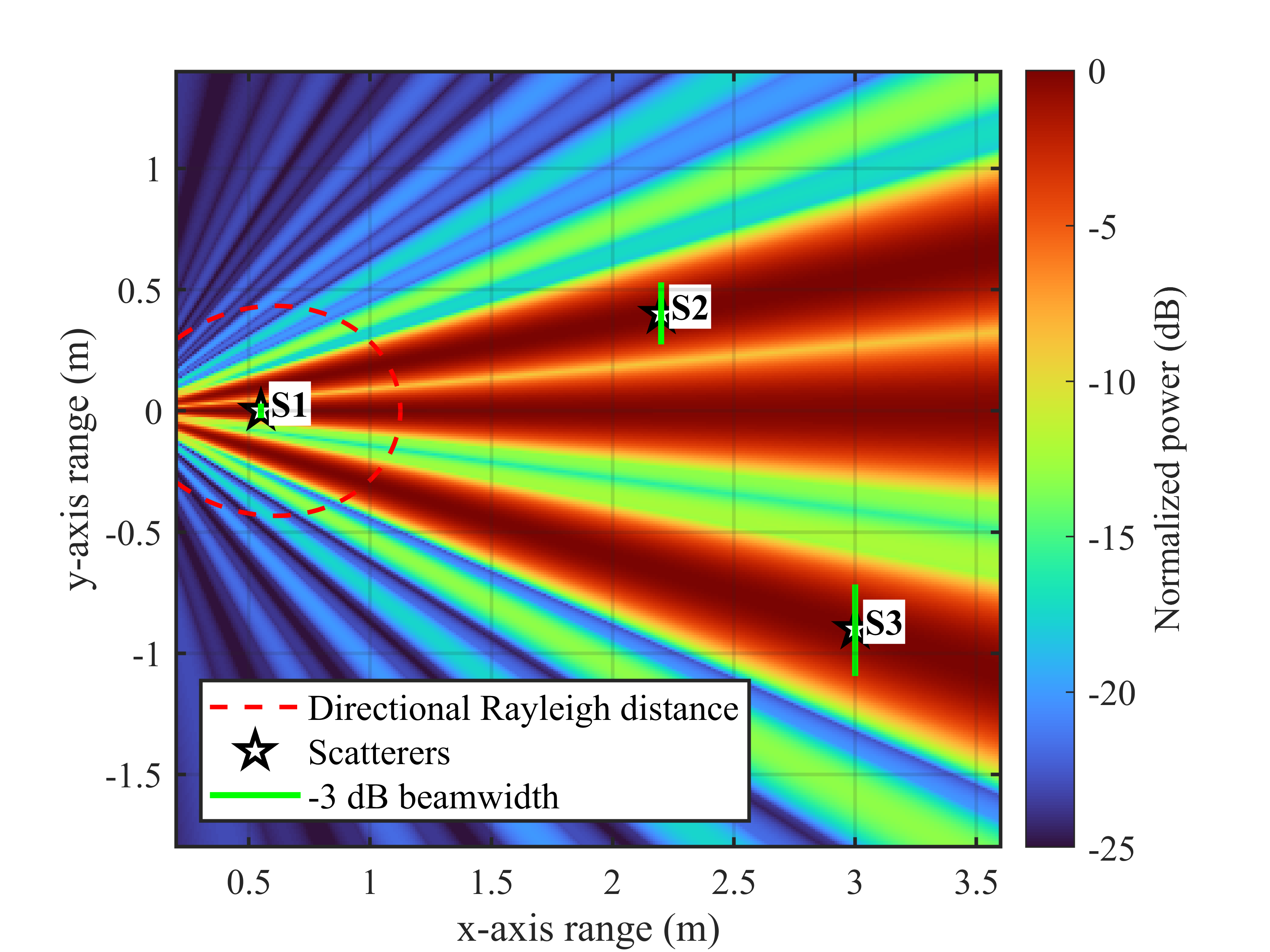}}
        \caption{Normalized power distribution of the BS downlink beamforming using MRT.}
        \label{downlink}  \vspace{-20 pt}
\end{figure}

\begin{figure}[t]
    \centerline{\includegraphics[width=6.5cm]{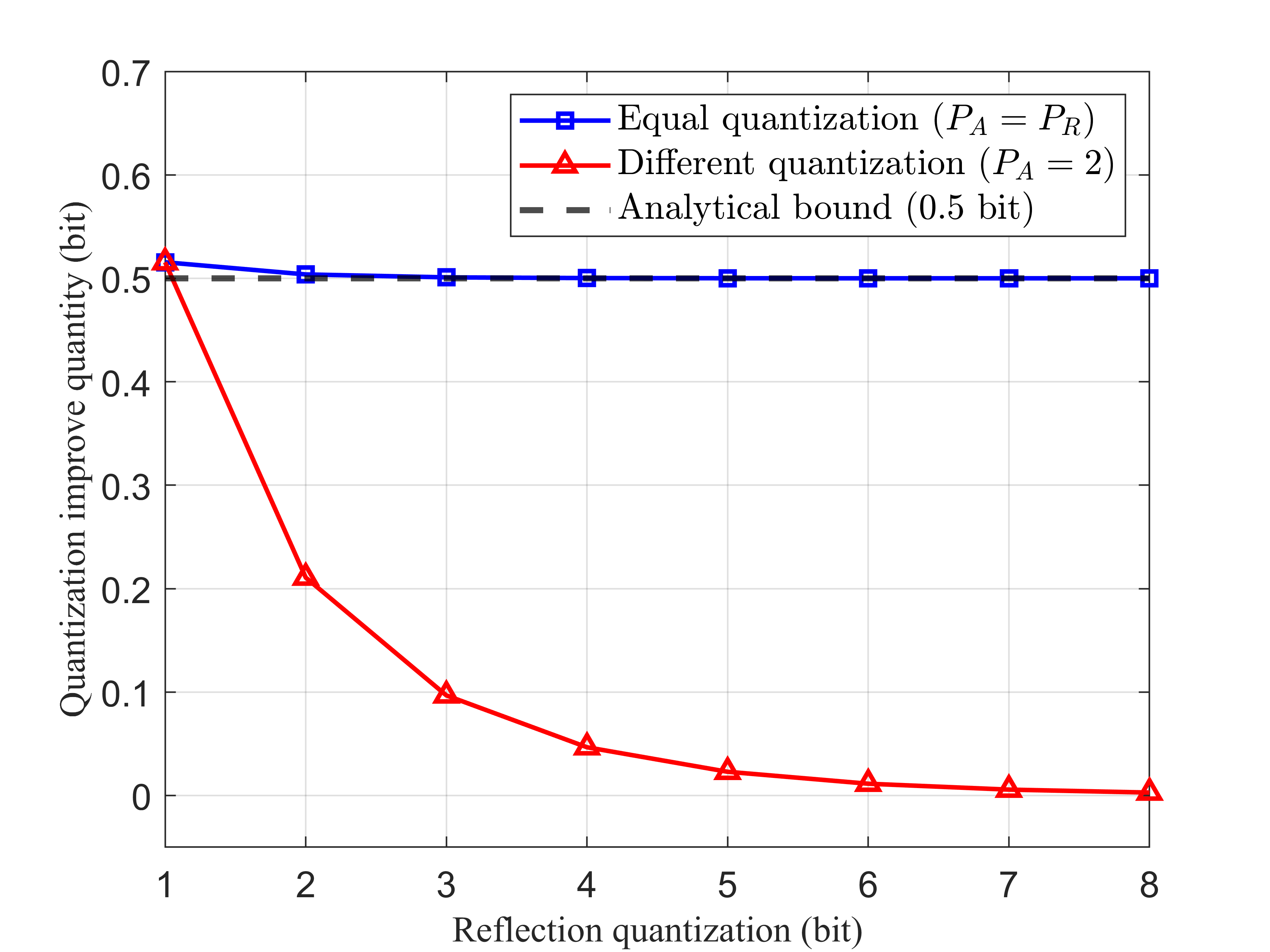}}
        \caption{{The quantization improvement of the proposed mode-diversity sensing scheme versus the reflection quantization resolution.}}
        \label{bit_improve}        \vspace{-15pt}
\end{figure}

\begin{figure}[t]
    \centerline{\includegraphics[width=10cm]{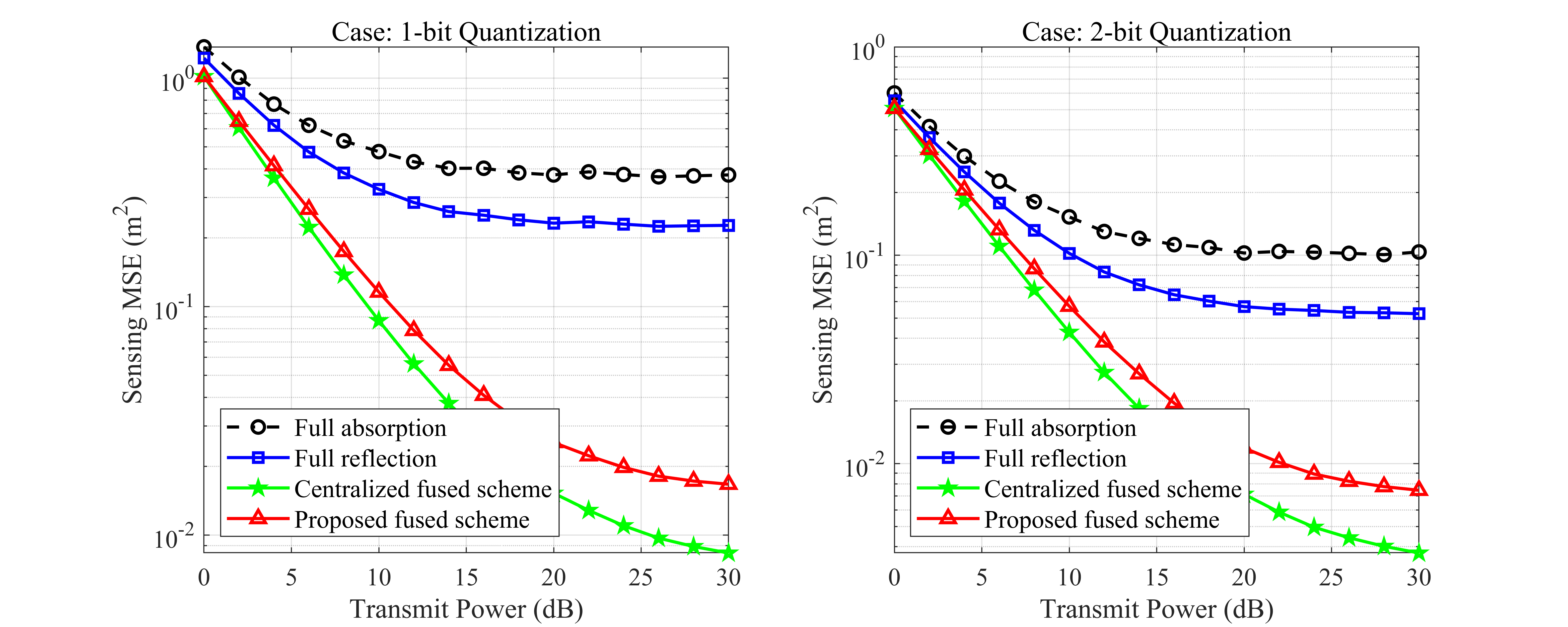}}
        \caption{Sensing MSE versus transmit power under 1-bit (left) and 2-bit (right) phase shift quantization.}
        \label{sensing_MSE} \vspace{-15pt}
\end{figure}

\begin{figure}[t]
    \centerline{\includegraphics[width=6.5cm]{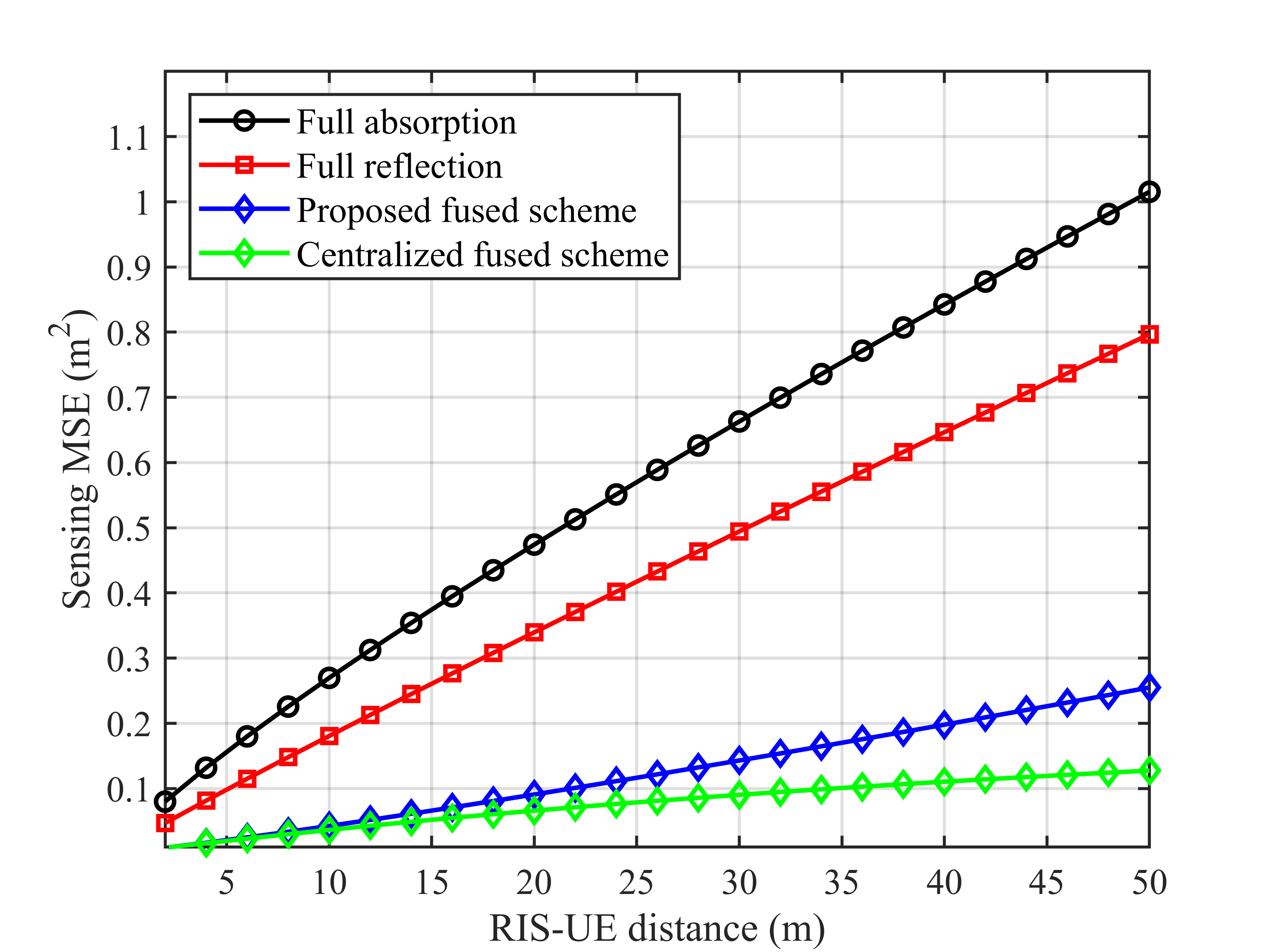}}
        \caption{\color{blue}Sensing MSE versus RIS-UE distance with centralized and decentralized benchmarks.}
        \label{MSE_RISdistance} \vspace{-15pt}
\end{figure}

\begin{figure}[t]
    \centerline{\includegraphics[width=6.5cm]{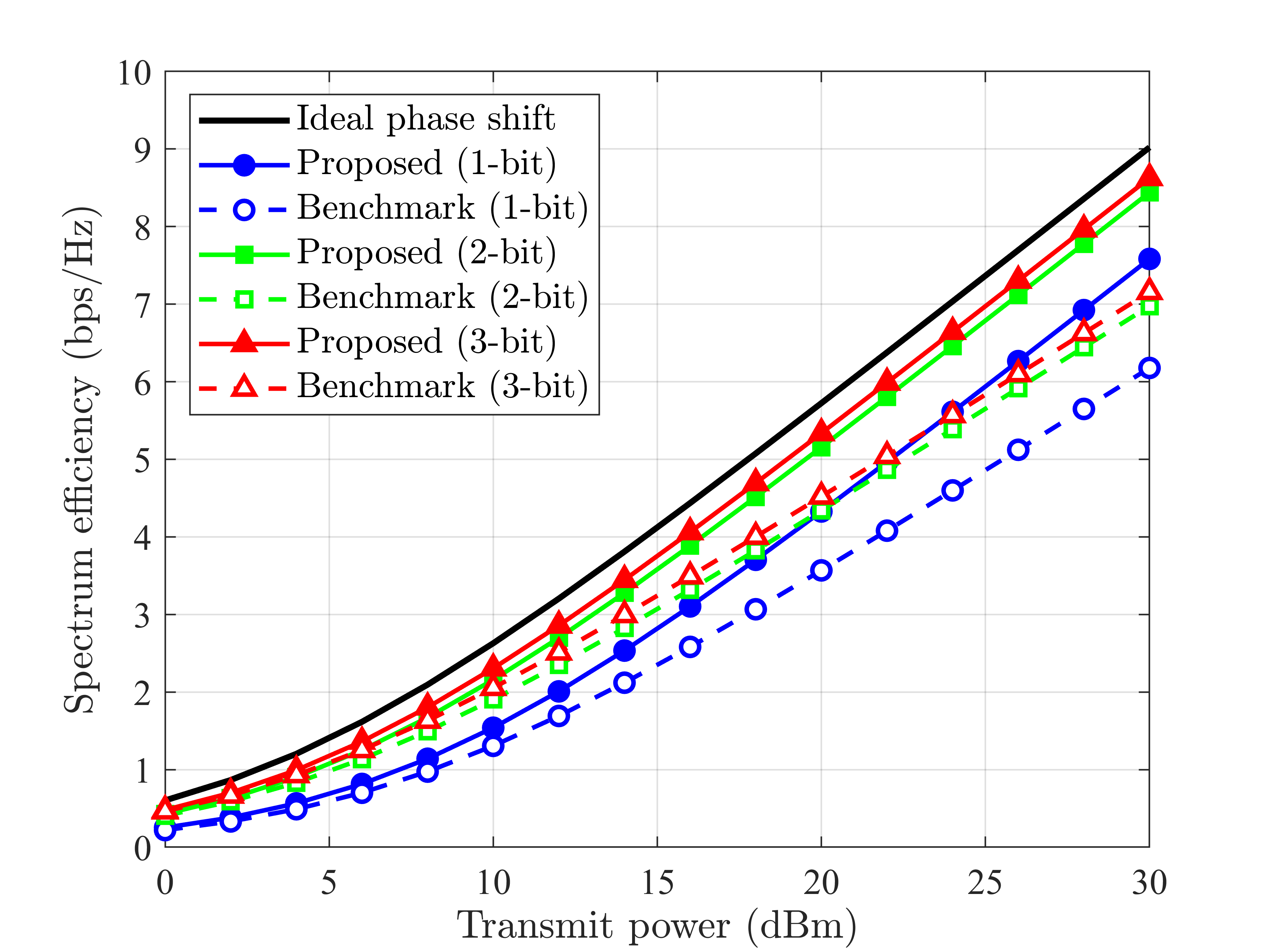}}
        \caption{Spectrum efficiency versus the transmit power in dBm under different resolution of phase shifters.}
        \label{capacity_under_discrete} \vspace{-15pt}
\end{figure}

\begin{figure}[t]
    \centerline{\includegraphics[width=6.5cm]{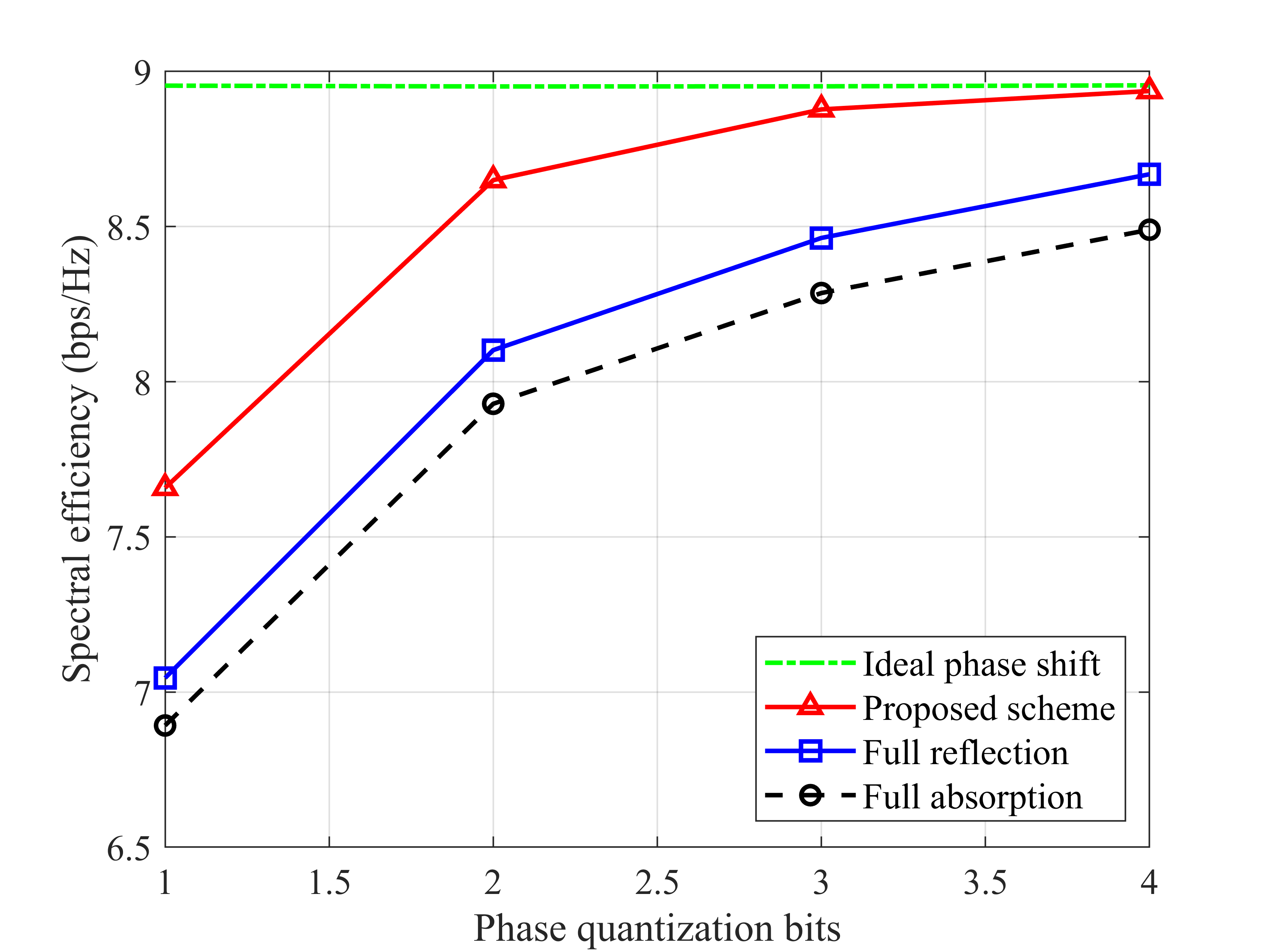}}
        \caption{Spectrum efficiency versus quantization bit of phase shift.}
        \label{capacity_bit}        \vspace{-15pt}
\end{figure}

\begin{figure}[t]
    \centerline{\includegraphics[width=6.5cm]{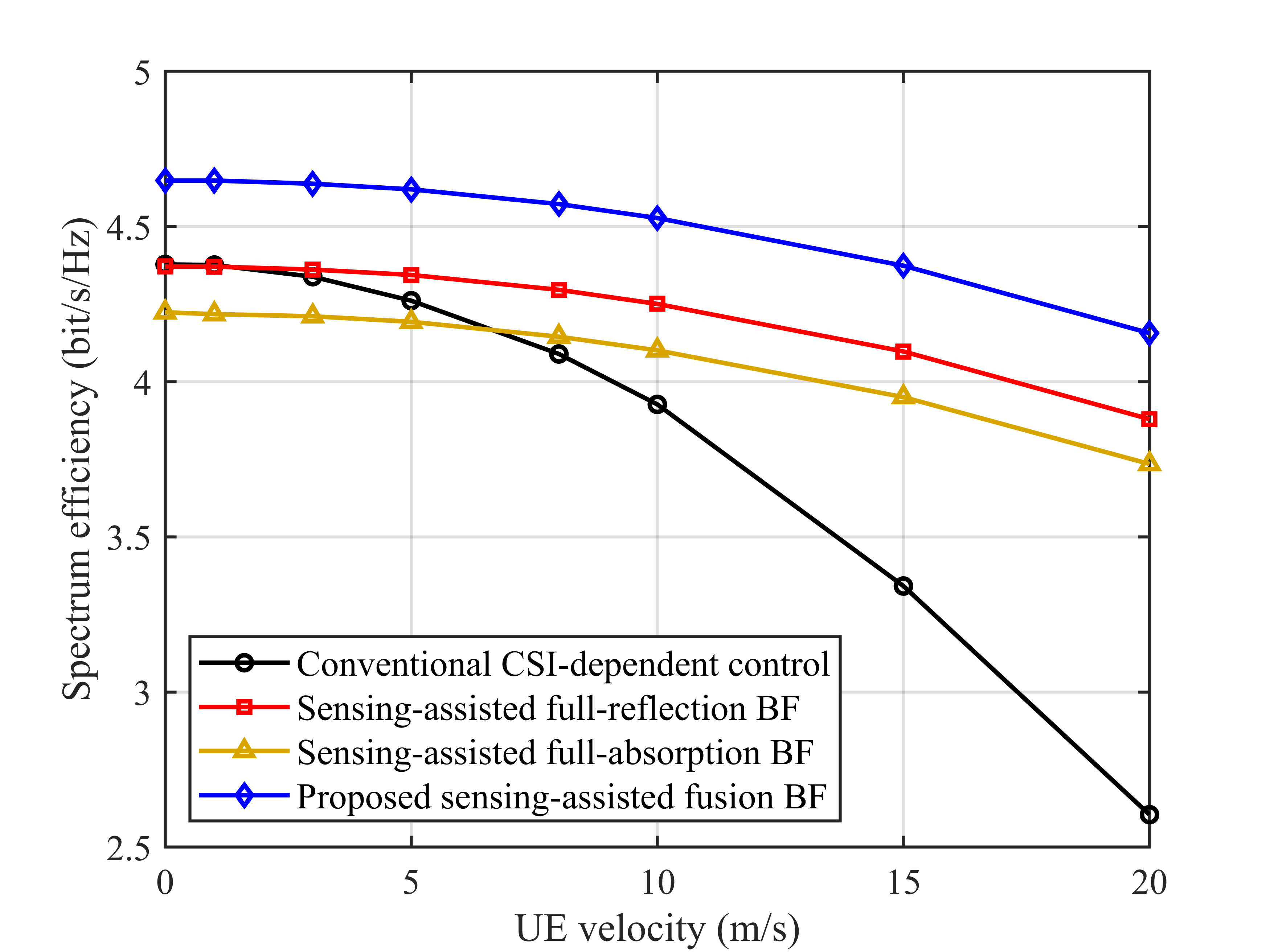}}
        \caption{Spectrum efficiency versus UE's velocity.}
        \label{capacity_mobility}        \vspace{-15pt}
\end{figure}

\section{Numerical Results}
In this section, we evaluate the performance of the proposed decentralized sensing and communication scheme including the OMP-based channel reconstruction and mode-diversity enhanced sensing algorithm over different conditions. The simulation parameters are set as follows unless specified otherwise. The operation frequency is set to 30 GHz, the center of Tx is located at $\left(0, 0, 15\right)$ equipped with 16 antennas spacing $\lambda/2$, the UE is located at $\left(10, 10, 1.5\right)$, the RIS consists of $50\times 50$ elements with a spacing of $\lambda$, which is deployed in $x-z$ plane near the UE side with its center being placed at $\left(8, 8, 10\right)$, the RIS controller is deployed in front of the RIS at $\left(8, 8, 10.5\right)$. The transmit power and all noise power including uplink and downlink are set to 30 dBm and -90 dBm, respectively, the amplitude of the reflected gain and absorbed gain $\alpha_r$ and $\alpha_a$ are set to $\alpha_r=\alpha_a=0.8$, respectively, the antenna gains of Tx and UE are set to 15 dBi and 0 dBi, respectively, the number of scatterers are set to $L=3$. Since hologram-based self-controlled RIS relies on different sensing hardware, synchronization protocols, and channel-knowledge assumptions, a direct prototype-level comparison is not straightforward. Thus, we compare with functionally related sensing-assisted benchmarks under the same near-field channel, RIS aperture, transmit power, and finite phase-resolution settings. The full-reflection benchmark represents reflection-only self-controlled or hologram-based RIS after RIS-side UE sensing, without reflection/absorption mode diversity. Therefore, its comparison with the proposed fused scheme highlights the gain of the proposed mode-diversity mechanism under the same discrete phase-shift constraints. {\color{blue}Accordingly, the existing sensing-assisted RIS schemes considered in this paper are modeled as single-mode sensing-assisted schemes and are represented by the full-reflection benchmark under the same near-field channel and discrete phase-shift constraints.}

Fig.~\ref{OMP} evaluates the robustness of the proposed channel reconstruction scheme against the number of scatterers ($L$) compared with the benchmark scheme using least squares (LS) approaches under different pilots. Therein, the LS with low overhead and full pilots denote the cases that half and all antennas transmit pilots, respectively. As shown in Fig.~
\ref{OMP}, the LS with low overhead exhibits poor performance because the number of pilots is insufficient to solve the underdetermined system in the near-field domain. In contrast, the proposed OMP-based channel reconstruction scheme leverages the inherent spatial sparsity of near-field channels. In the sparse regime (low $L$), it achieves reconstruction accuracy comparable to the LS with full pilots benchmark but with significantly reduced pilot overhead. Nevertheless, as $L$ increases, the sparsity assumption weakens, leading to a gradual rise in NMSE. This is because the increase of $L$ also increases the residual, leading to a error propagation effect if some paths are not well estimated. Hence, for typical 6G millimeter-wave/THz environments characterized by limited scattering clusters, the proposed scheme exhibits superiority over LS schemes.

{Fig.~\ref{downlink} visualizes the normalized BS-side beamforming pattern reconstructed from the estimated scatterer parameters. The three representative scatterers are denoted by S1, S2, and S3 at $(0.55,0,0)$ m, $(2.2,0.4,0)$ m, and $(3,-0.9,0)$ m, respectively. According to the directional Rayleigh-distance criterion, S1 is located inside the near-field focusing region, whereas S2 and S3 are beyond their corresponding directional Rayleigh distances. It can be observed that the beam footprint around S1 is more concentrated, while the beam footprints around S2 and S3 become wider after the directional Rayleigh distance is exceeded. This verifies that the near-field focusing effect weakens beyond the directional Rayleigh-distance region, and the physical transverse beamwidth increases as the beam gradually behaves like a far-field angular beam.}

{
Fig.~\ref{bit_improve} evaluates the equivalent quantization improvement of the proposed mode-diversity sensing scheme versus the reflection quantization resolution. For the equal-quantization case with $P_A=P_R$, the improvement remains close to the 0.5-bit analytical reference, verifying the effectiveness of the proposed scheme in the low-resolution regime. For the asymmetric case with fixed $P_A=2$ and varying $P_R$, the improvement is still close to 0.5 bit at $P_R=1$, but gradually decreases as $P_R$ increases. This is because the fixed low-resolution absorption branch provides less additional phase-error diversity when the reflection branch becomes more accurate. Therefore, the proposed scheme is most beneficial under low-resolution hardware constraints, and the 0.5-bit result should be interpreted as a balanced-case analytical reference rather than a universal lower bound.
}

{
Fig.~\ref{sensing_MSE} shows the sensing MSE versus transmit power under 1-bit and 2-bit phase-shift quantization, where the left and right subfigures correspond to the 1-bit and 2-bit cases, respectively. The centralized fused scheme achieves the lowest MSE by performing BS-side joint fusion and mode optimization using information from both the RIS and the UE, but requires higher control signaling and computational complexity. The proposed decentralized fused scheme yields slightly higher MSE than the centralized scheme, while still significantly outperforming the full absorption and full reflection benchmarks, demonstrating a favorable performance-complexity tradeoff. Moreover, the performance gap between the proposed and benchmark schemes becomes smaller from 1-bit to 2-bit quantization, since the proposed mode selection mitigates the quantization-induced phase mismatch by selecting the mode with better normalized contribution capability. Therefore, the proposed scheme provides an effect analogous to improving phase-shift quantization accuracy, especially in the low-resolution regime.
}

{\color{blue}
Fig.~\ref{MSE_RISdistance} investigates the sensing MSE versus the RIS-UE distance under 1-bit phase-shift quantization for the full-absorption, full-reflection, proposed decentralized fused, and centralized fused schemes. The centralized fused scheme is included as a performance upper-bound benchmark, which jointly processes the sensing information from both branches at the BS at the cost of additional signaling and computational overhead. As shown in Fig.~\ref{MSE_RISdistance}, it achieves the lowest MSE, while the proposed decentralized fused scheme exhibits slightly higher MSE but consistently outperforms the two single-mode benchmarks. Moreover, the sensing MSE of all schemes increases with the RIS-UE distance because the received sensing power decreases and the range-dependent near-field phase variation becomes weaker, reducing the spatial discrimination capability. At larger distances, the MSE variation gradually slows down as the performance becomes increasingly limited by phase quantization, noise, and finite scanning resolution.} {\color{blue} It is noteworthy that a finite no-RIS sensing-MSE benchmark is not included in Fig.~\ref{MSE_RISdistance}. In the considered architecture, removing the RIS while retaining the single-antenna controller at the same location leaves only the direct UE-controller observation, which cannot uniquely determine the three-dimensional UE location due to the lack of independent spatial information. Therefore, the corresponding 3D localization problem becomes unidentifiable rather than yielding a finite constant MSE bound. 
}

Fig.~\ref{capacity_under_discrete} shows the achievable spectrum efficiency versus the transmit power in dBm under different resolution of phase shifters. As shown in Fig.~\ref{capacity_under_discrete}, a consistent performance is observed where the proposed decentralized sensing and communication scheme uniformly outperforms the benchmark scheme that exploiting full reflection element across all quantization levels. Notably, the performance gap is most pronounced in the 1-bit regime. Therein, the proposed architecture effectively compensates for the severe quantization loss (theoretically $\sim3.9$ dB for 1-bit) by leveraging the absorption mode to mute elements with large phase misalignments. Furthermore, the curves for the same bit depth appear parallel in the high-SNR regime, indicating that the proposed scheme provides a constant array gain advantage. As the resolution increases to 3 bits, the quantization error naturally diminishes, leading to a convergence of the proposed and benchmark schemes towards the ideal continuous phase bound.

Fig.~\ref{capacity_bit} plots the spectrum efficiency of the proposed decentralized sensing and communication scheme versus quantization bit of phase shift. As shown in Fig.~\ref{capacity_bit}, the proposed multi-functional RIS architecture outperforms the benchmark schemes with full reflection and absorption cases, yielding significant spectrum efficiency gains in the low-resolution regime (1-2 bits). Such performance gain is dominated by the improvement of UE's location for the RIS-UE link. Therein, by virtually improving the quantization accuracy of phase shift, the quantization error can be greatly mitigated in the low-resolution regime to achieve a significant localization accuracy, so that the downlink beam can be directed towards UE's true location. As the quantization level improves, the phase alignment of benchmark schemes correspondingly increases, so that the spectrum efficiency converges to the ideal phase shift case, confirming that the proposed multi-functional RIS strategy is an efficient solution under practical hardware constraints.

{ Fig.~\ref{capacity_mobility} evaluates the spectrum efficiency versus UE velocity under a 5G NR slot-based transmission structure. In each slot, the RIS performs sensing-assisted UE localization and then updates the RIS configuration and BS beamforming according to the latest sensed UE position. The conventional CSI-dependent control benchmark relies on outdated CSI without explicit velocity tracking, and thus suffers from severe channel aging and beam mismatch as the UE velocity increases. In contrast, the sensing-assisted schemes update the beamforming according to the current sensing result, leading to better mobility robustness. The proposed sensing-assisted fusion beamforming achieves the highest spectrum efficiency because it exploits both reflection-mode and absorption-mode sensing information. Although the spectrum efficiency of all schemes decreases with UE velocity, the proposed scheme maintains a clear advantage over the full reflection, full absorption, and conventional CSI-dependent benchmarks, demonstrating its slot-level adaptability to UE mobility. }

\vspace{-10pt}
\section{Conclusions}
In this paper, we proposed a novel multi-functional RIS-assisted decentralized sensing and communication framework to address the challenges of high pilot overhead and phase quantization errors in near-field 6G networks. An OMP-based algorithm was developed to reconstruct the near-field BS-RIS channel by exploiting environmental sparsity and spatial similarity. {Furthermore, by exploiting the reflection/absorption mode diversity, the proposed scheme achieves an equivalent soft improvement of phase-quantization accuracy under the balanced two-mode phase-error model, with an approximate 0.5-bit gain predicted by the asymptotic analysis}. Simulation results demonstrated that the proposed decentralized strategy can effectively suppress phase shift quantization errors. %This architecture provides a compatible and energy-efficient solution for the deployment of large-aperture RIS in future 6G ecosystems.

\vspace{-15pt}
\bibliography{References}
\bibliographystyle{ieeetr}

\end{document}